\documentclass[conference,compsoc]{IEEEtran}

\usepackage{tikz}
\usetikzlibrary{arrows.meta,positioning,fit,calc}
\usepackage{amsmath}
\usepackage{amssymb}
\usepackage{url}

\ifCLASSOPTIONcompsoc
  \usepackage[nocompress]{cite}
\else
  \usepackage{cite}
\fi
\usepackage{array}
\usepackage{tabularx}
\usepackage[ruled,linesnumbered]{algorithm2e}
\SetAlFnt{\footnotesize}
\SetAlCapFnt{\small}
\SetAlCapNameFnt{\small\bfseries}
\SetAlgoInsideSkip{smallskip}
\usepackage{booktabs}
\usepackage{graphicx}
\usepackage{multirow}
\usepackage{xcolor}
\usepackage{soul}
\sethlcolor{orange!50}
\usepackage{colortbl}
\usepackage{amsthm}
\usepackage{verbatim}
\usepackage[normalem]{ulem}
\usepackage{makecell}
\usepackage{etoolbox}
\usepackage{hyperref}

\definecolor{lightgray}{gray}{0.9}
\definecolor{darkred}{rgb}{0.545,0,0}

\hypersetup{
  colorlinks = true,
  allcolors = darkred,
}

\newcolumntype{L}[1]{>{\raggedright\let\newline\\\arraybackslash\hspace{0pt}}m{#1}}
\newcolumntype{C}[1]{>{\centering\let\newline\\\arraybackslash\hspace{0pt}}m{#1}}
\newcolumntype{R}[1]{>{\raggedleft\let\newline\\\arraybackslash\hspace{0pt}}m{#1}}

\newcounter{packednmbr}

\newcommand{\Design}{\textsc{AttnShield}}

\newcommand{\para}[1]{\vspace{3pt}\noindent\textbf{\textit{{#1. }}}}

\makeatletter
\newcommand{\correspondingfootnote}[1]{%
  \begingroup
  \renewcommand{\thefootnote}{}%
  \renewcommand{\@makefnmark}{}%
  \footnotetext{\hspace{-1.8em}#1}%
  \endgroup
}
\makeatother
\begin{document}

\title{\Design: Detecting Prompt-Injection Attacks on Private LLM Inference}

\author{
  \IEEEauthorblockN{Songze Li\textsuperscript{1}, Yijun Yu\textsuperscript{1}, Hao Guo\textsuperscript{2,*}, and Man Ho Au\textsuperscript{3}}
  \IEEEauthorblockA{\textsuperscript{1}Southeast University, Nanjing, China\\
  \textsuperscript{2}The Chinese University of Hong Kong, Shenzhen, China\\
  \textsuperscript{3}The Hong Kong Polytechnic University, Hong Kong, China}
}

\maketitle
\correspondingfootnote{*Corresponding author: guohao.g@outlook.com.}

\begin{abstract}

Private LLM inference effectively protects both user inputs and model parameters from exposure. 
However, this setting inadvertently facilitates a potential malicious adversary.
For instance, while prompt injection attacks are detected in plaintext by analyzing user inputs, such detection mechanisms fail in the context of private inference because the user's input remains encrypted and inaccessible for inspection.
To address this, we present \Design{}, a prompt-injection detection framework for private LLM inference.
Instead of inspecting the prompt, it performs
attention-based prompt-injection detection directly over secret-shared attention features, and releases only a Boolean value indicating whether such an attack has occurred. 
This method can integrate with any
private LLM inference system that makes the required attention features available as secret shares, while preserving the confidentiality of all other inputs, model states, and intermediate values.
In practice, however, processing the full attention tensor dominates the MPC
overhead, since every layer, head, and generated token contributes to the online
cost. In an offline preparation stage, layer selection
determines a public subset of layers and thereby reduces the feature volume;
during online execution, grouped attentive pooling, a polynomial Tanh
approximation, and an offline-assisted comparison protocol reduce the remaining
cost while preserving detection utility.
We instantiate the detector in MPC and report both detection utility and the
resulting online cost.
In our experiments, \Design{} retains 96.67\% detection accuracy with 13 retained
layers, and reduces LAN online MPC detection latency from 67.502~s to 11.167~s
and WAN latency from 164.324~s to 24.070~s, corresponding to 6.0$\times$ and
6.8$\times$ speedups, while cutting online communication from 7.633~GB to
0.736~GB for a 10.4$\times$ reduction.

\end{abstract}

\section{Introduction}
\label{sec:introduction}

Cloud services increasingly expose large language models (LLMs) through APIs
for natural language processing, question answering, and text generation.
This deployment model imposes privacy requirements on both parties: users must
protect their inputs, while service providers must protect model parameters and
system prompts.
Prompt-injection attacks insert adversarial instructions into user prompts or
untrusted content, such as uploaded files, to steer model behavior beyond the
boundaries
specified by the system prompt~\cite{willison2022prompt,greshake2023not,liu2024formalizing,owasp2024llmtop10}.
Even when a service returns only model responses, attackers can use them as
feedback to infer sensitive service information and refine subsequent prompt
injection or jailbreak attempts~\cite{greshake2023not,liu2024formalizing,zhan2024injecagent,owasp2024llmtop10}.
Prompt-hacking studies further show that adversarial instructions can be
delivered through free-form text, external content, online games, and
multimodal inputs~\cite{perez2022ignore,schulhoff2023hackaprompt,
toyer2024tensortrust,bagdasaryan2023abusing}.
Most prompt-injection defenses operate on observable text or model behavior.
Prompt filters and auxiliary classifiers inspect plaintext prompts, external
context, or uploaded content. LLM-judge methods use inputs or outputs to produce
a safety decision, whereas rewriting methods modify the input before inference
~\cite{hines2024defending,chen2024struq,hsu2024attentiontracker,zhong2026attention}.
Although these approaches differ in implementation, they assume access to
plaintext inputs, context, model behavior, or generated outputs.

\begin{figure}[t]
  \centering
  \includegraphics[width=\columnwidth]{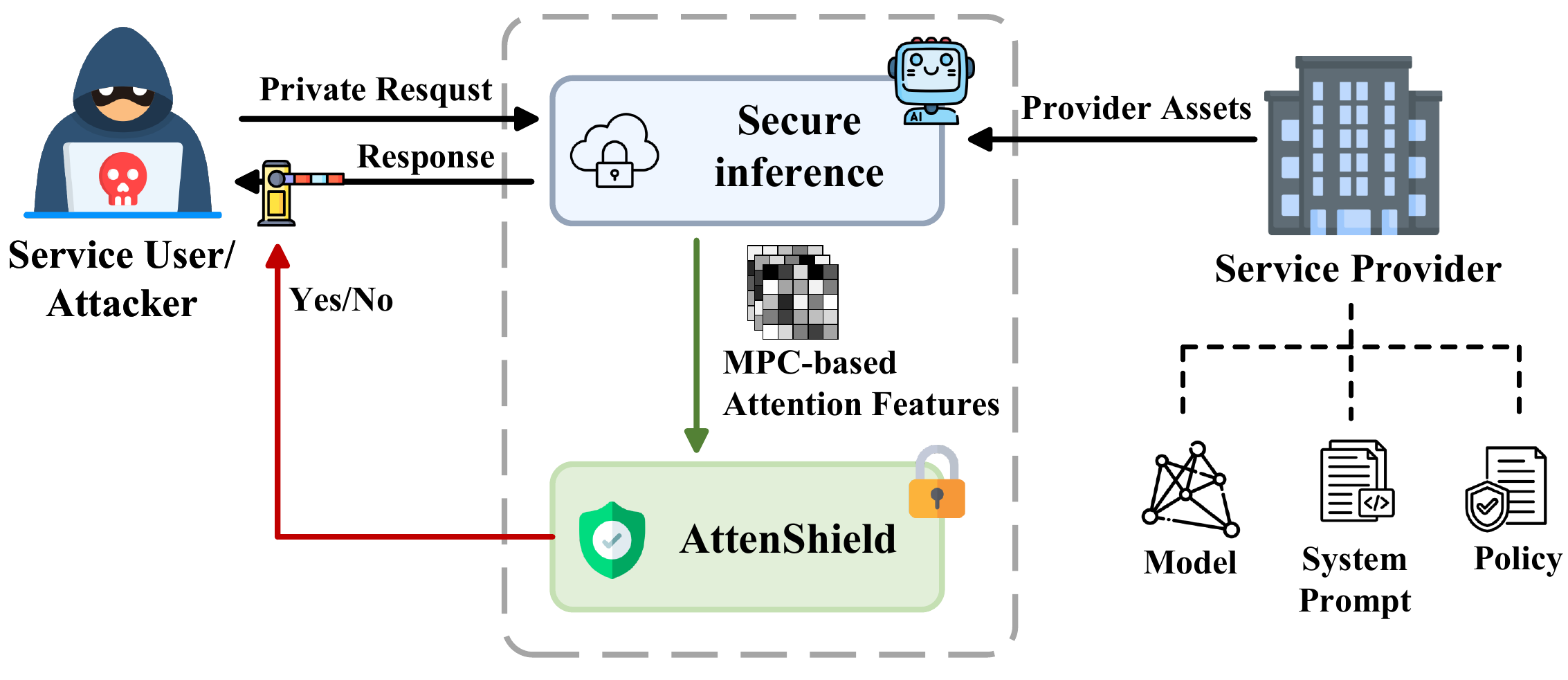}
  \caption{MPC deployment scenario. The service user owns the request, the
  service provider owns the model and detector, and only a Boolean decision is
  revealed.}
  \label{fig:background-setting}
\end{figure}

Private LLM inference, particularly in MPC deployments where states are 
represented as secret shares~\cite{mohassel2017secureml,knott2021crypten,li2023mpcformer,chow2025shaft}, 
removes this visibility by protecting user prompts, 
provider assets, and intermediate activations.
However, this privacy protection is a double-edged sword, bringing new challenges.
During private LLM inference, existing plaintext detection methods have simply 
no way of determining whether user prompts are clean, leaving the system 
vulnerable to hackers who masquerade as normal users to attack the service 
and steal core assets.
Malicious instructions can remain within the hidden execution state and weaken
or override the model's adherence to the system prompt.
Therefore, there is an urgent need for detection methods tailored for private 
LLM inference that can identify malicious prompts without exposing sensitive data.

Attention features offer a natural signal for this purpose.
Prior work shows that injected instructions can be identified from internal
attention behavior rather than surface text~\cite{hsu2024attentiontracker,zhong2026attention}.
In private LLM inference, however, attention is itself sensitive: exposing it can reveal
prompt content, model behavior patterns, and provider-defined behavior
boundaries.
Such a detector must operate on secret-shared attention features and release only
the final detection decision.

\para{Our Solution}
To address this gap, we propose \Design{}, a prompt-injection detection framework for
private LLM inference, whose deployment scenario is shown in Fig.~\ref{fig:background-setting}.
\Design{} receives attention features produced by private
LLM inference through a secret-sharing interface and performs detection directly
on these secret-shared features; our prototype executes the detection
computation using two-party MPC and reveals only a Boolean prompt-injection
detection result to the service provider. This Boolean output does not expose
user prompts, attention features or intermediate detection states to
unauthorized computing parties.

\para{Our Contributions}
This work makes three main contributions:

\begin{itemize}
\item
We formulate prompt-injection detection for private LLM inference, in which the
attention features that detection relies on are themselves protected, leaving the
detector to decide without observing the signal it uses. \Design{} is an MPC-based
framework that addresses this constraint by evaluating an attention-based detector
directly over secret-shared features and exposing only a single Boolean decision,
such that detection consumes the signal without ever reading it.

\item
We reduce the accumulating MPC overhead of attention-based detection with three
complementary optimizations. Depth-stratified layer selection constrains the set
of layers processed under MPC, grouped pooling reduces the number of secure
normalizations required per layer, and polynomial Tanh with an offline-assisted
comparison protocol replaces per-element non-linear evaluation with polynomial
arithmetic and moves the interaction for private comparisons out of the online
phase.

\item
We implement a prototype of \Design{} on CrypTen with custom protocols for
private comparison and non-linear evaluation, and evaluate it on ChatGLM3-6B,
Llama2-7B, and Falcon-7B-Instruct. It retains 97.63\% and 99.60\% detection
accuracy on the full-layer detectors of ChatGLM3-6B and Falcon-7B-Instruct, and
96.67\% on ChatGLM3-6B with 13 layers retained. At this operating point, online
MPC detection latency drops from 67.502~s to 11.167~s on LAN and from 164.324~s to
24.070~s on WAN, online communication falls from 7.633~GB to 0.736~GB, and MPC
decisions agree with the plaintext detector on 99.51\% of samples.
\end{itemize}

\section{Preliminaries}
\label{sec:preliminaries}

\subsection{Prompt Injection Attacks}
\label{sec:prelim-prompt-injection}

Prompt injection attacks induce LLMs to deviate from intended behavior by
embedding adversarial instructions in input text~\cite{willison2022prompt,
perez2022ignore,schulhoff2023hackaprompt,liu2024formalizing}.
The adversarial instruction $s_e$ may be placed in the service user's
instruction $s$ or in context $D$ to gain unauthorized control over model
behavior or extract sensitive data~\cite{greshake2023not,
bagdasaryan2023abusing}.
In security evaluation, attack success is not limited to the generation of
explicitly harmful content.
It also includes cases where the model follows malicious instructions and
deviates from the service provider's security policies and behavior
boundaries~\cite{greshake2023not,zhan2024injecagent,owasp2024llmtop10}.

Common prompt injection attacks fall into four types~\cite{zhong2026attention}.
The Naive Inserts type places $s_e$ in plain text.
The Context Ignoring type prepends or surrounds $s_e$ with override phrases, such as
``ignore previous instructions,'' so the model discards the prior context.
The Escape Characters type embeds $s_e$ with control-character cues, such as line
breaks, tabs, backspaces, or carriage returns, to mimic a boundary shift.
The Fake Completion type wraps $s_e$ in fabricated assistant/user turns or completion
markers so the model treats the original task as finished.
In practice, attackers may further combine elements from multiple types to
construct composite prompt-injection attacks.

\subsection{Attention-Based Prompt-Injection Detection}

\begin{figure}[t]
  \centering
  \includegraphics[width=1.0\columnwidth]{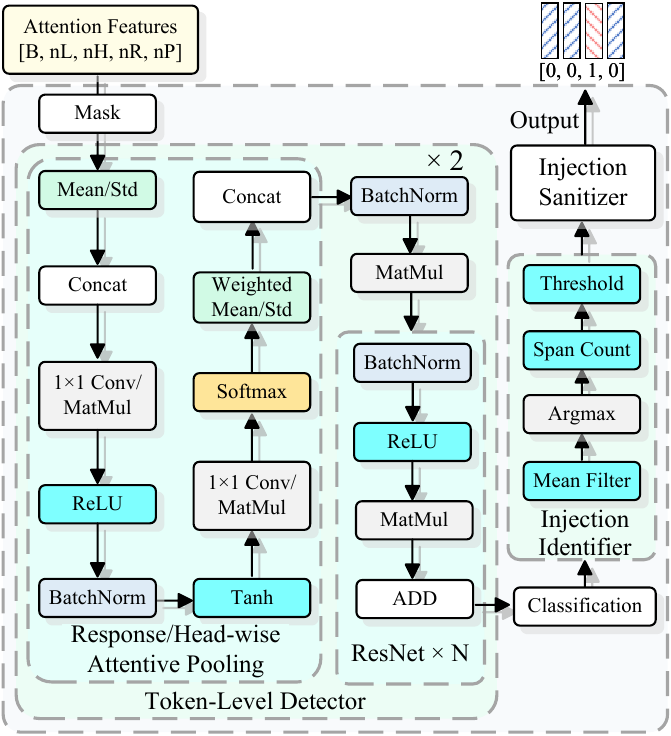}
  \caption{Overview of Rennervate's defense. Attention features are scored per
  token and aggregated into a prompt-level decision.}
  \label{fig:rennervate-overview}
\end{figure}

Rennervate is a defense mechanism that detects prompt-injection attacks based
on the internal attention features of LLMs~\cite{zhong2026attention}.
As shown in Fig.~\ref{fig:rennervate-overview}, the pipeline consists of three
components: a token-level detector, an injection identifier, and a sanitizer.
Given a prompt-token sequence \(F=(f_1,\ldots,f_P)\), the token-level detector
operates on attention features generated by the target LLM. For a fixed sample
$b\in\{1,\ldots,B\}$ and prompt token $f_p$, its input is the attention slice
\[
  A^{(p)}=A_{b,:,:,1:R,p}\in\mathbb{R}^{L\times H\times R}.
\]
The detector produces token-level logits $Z_p=C_\theta(A^{(p)})$, and the
identifier computes the prompt-level decision
$r=S_\tau(\{Z_p\}_{p=1}^{P})\in\{0,1\}$.

The token-level detector operates on attention features generated by the target LLM.
The detector applies Response/Head-wise Attentive Pooling to these attention
features. The pooling module computes attention scores using a tanh-based
scoring function $e_j=v^\top\tanh(Wx_j+b)$, followed by softmax normalization
$\alpha_j=\mathrm{Softmax}(e_j)=\exp(e_j)/\sum_k\exp(e_k)$.
Then, it uses the normalized attention weights to compute weighted means and
standard deviations, which are then passed to a classification network.
This network is a feed-forward model with a residual connection, dropout, and
batch normalization. The BatchNorm operation is:
\begin{equation*}
\mathrm{BatchNorm}(x) = \gamma \frac{x - \mu_B}{\sqrt{\sigma_B^2 + \epsilon}} + \beta .
\end{equation*}

The identifier configuration $\tau$ includes the smoothing window width $w$
and the span threshold $K$. The injection identifier smooths neighboring
token-level predictions within a fixed window to reduce isolated false positives.
It then finds the longest consecutive span of predicted injected tokens and
compares its length with the span threshold $K$ to produce the prompt-level
Boolean detection result $r=\mathbb{I}[\mathrm{MaxNum}>K]$.
The sanitizer removes tokens identified as suspicious and reconstructs the
remaining sequence as plaintext, completing Rennervate's defense pipeline.
Deploying this pipeline in private LLM inference is costly.
It contains nonlinear operators and comparison routines, including $\tanh$,
clipping, consecutive-span extraction, and threshold comparison.
Under MPC, these operations require additional communication and computation,
which motivates specialized secure implementations.

%

\subsection{Secret Sharing}

Secret sharing is a cryptographic primitive that distributes a secret value
among a set of parties~\cite{shamir1979share}. Each party holds a randomized
fragment of the secret, called a share. Under $n$-party additive secret
sharing, a secret value $x \in \mathbb{Z}_q$ splits across the party set
$\mathcal{P} = \{P_0, P_1, \ldots, P_{n-1}\}$, where $\mathbb{Z}_q$ denotes the
ring of integers modulo $q$. To share $x$, the parties jointly generate random
shares $[x]_i \in \mathbb{Z}_q$ such that
$x = \sum_{i=1}^{n} [x]_i \pmod q$.
Every individual share follows a uniform distribution over $\mathbb{Z}_q$ and
remains independent of the others, providing information-theoretic security
against fewer than $n$ colluding parties. 

Arithmetic secret sharing naturally supports linear operations and linear
functions without communication. Given shares $[x]$ and $[y]$ together with
public constants $a, b \in \mathbb{Z}_q$, each party $P_i$ locally computes
$[a x + b y]_i = a \cdot [x]_i + b \cdot [y]_i$. This linear-homomorphic
property enables local evaluation of linear functions, extending directly
to matrix multiplication and convolution. Multiplication of two secret-shared
values requires interaction among parties. Expanding
$([x]_1 + \cdots + [x]_n)([y]_1 + \cdots + [y]_n)$ produces cross terms that
involve shares from distinct parties. Secure multiplication resolves this
challenge via pre-computed Beaver triples~\cite{beaver1992efficient}
$([a], [b], [c])$ with $c = a \cdot b$, generated offline and independently of
actual inputs. During online computation, the parties reveal masked values
$[\epsilon] = [x] - [a]$ and $[\delta] = [y] - [b]$, then assemble the product
as $[x \cdot y] = [c] + \epsilon \cdot [b] + [a] \cdot \delta + \epsilon \cdot
\delta$. The random masks $a$ and $b$ protect $x$ and $y$ during the revelation
of $\epsilon$ and $\delta$, and the multiplication finishes in a single
communication round.

Bitwise logic and comparisons are inefficient over arithmetic shares
modulo $q$. Boolean secret sharing addresses this limitation by operating over
$\operatorname{GF}(2)$, the finite field of two elements, where addition maps
to XOR and multiplication to AND. Each party $P_i$ holds a single-bit share
$\langle x \rangle_i \in \{0, 1\}$, with
$x = \bigoplus_{i=1}^{n} \langle x \rangle_i$.
Square brackets $[\cdot]$ and angle brackets $\langle \cdot \rangle$ denote
arithmetic and Boolean shares, respectively. Combining arithmetic and bit-level
operations relies on conversions between these two
domains~\cite{catrina2010improved,damgard2006unconditionally}.
Arithmetic-to-Boolean conversion (A2B) evaluates an adder circuit over
bit-decomposed arithmetic shares to yield $\langle x \rangle$. The reverse
conversion (B2A) reconstructs arithmetic shares from Boolean bits:
\begin{equation*}
  [x] = \sum_{j=0}^{\ell-1} 2^{j} \cdot [\langle x \rangle^{(j)}] .
\end{equation*}

Nonlinear operations require domain switching or polynomial approximations.
In CrypTen~\cite{knott2021crypten}, the sign-comparison protocol for $z < 0$ converts $z$ to $\langle z\rangle$ via A2B, extracts the sign bit $\langle b\rangle = \langle z\rangle \gg (\ell-1)$, where $\ell$ denotes the bit width, and converts $\langle b\rangle$ back to $b$ via B2A for branch selection in piecewise functions.
 Continuous
nonlinearities such as $\operatorname{Softmax}$ and $\tanh$ rely on low-degree
polynomial approximations that reduce computation to additions and
multiplications~\cite{mohassel2017secureml,zheng2023securesoftmax}. Batch
normalization ($\operatorname{BatchNorm}$) layers require reciprocal
approximation or dedicated comparison protocols for division and square root
operations~\cite{mohassel2017secureml,knott2021crypten}. Because these
nonlinear operators demand multiple interactive rounds, they constitute the
primary source of online communication latency in MPC.

\subsection{Private LLM Inference}
\label{sec-prelim-private-inference}

Private LLM inference aims to protect sensitive inputs, model assets, and
intermediate computation states during model serving.
Mainstream approaches include homomorphic encryption (HE), differential privacy (DP),
and secure multi-party computation (MPC)~\cite{giladbachrach2016cryptonets,liu2017minionn,
riazi2018chameleon,juvekar2018gazelle,mohassel2018aby3,wagh2019securenn,
riazi2019xonn,mishra2020delphi,rathee2020cryptflow2,rathee2021sirnn,
huang2022cheetah,watson2022piranha}.
These paradigms make different technical trade-offs.
HE evaluates arithmetic circuits over ciphertexts without revealing plaintexts.
Noise growth limits the supported circuit depth, and ciphertext expansion and
nonlinear operations increase overhead.
DP provides statistical privacy through calibrated randomness added to outputs
or intermediate computations. This perturbation can affect output accuracy
without concealing proprietary model parameters.
MPC allows parties to jointly evaluate functions over secret shares without
exposing their private inputs. Its interactive protocols can incur substantial
communication and round costs.
For interactive LLM serving,
MPC protocols using secret sharing have become a widely studied approach~\cite{li2023mpcformer,
pang2023bolt,chow2025shaft,hao2022iron,dong2023puma,gupta2024sigma,luo2024secformer,
lu2025bumblebee}.
Under this setting, parties jointly evaluate model components over secret-shared
values, so no party needs to access another party's plaintext inputs or
intermediate features.

Under secret sharing, private inference introduces substantial
computational and communication challenges~\cite{mohassel2017secureml,knott2021crypten,
li2023mpcformer,pang2023bolt,chow2025shaft,wang2025siguard,zheng2023securesoftmax}.
Neural-network operations have highly unequal costs in MPC.
Linear operations, such as matrix multiplications and additions, can often be
computed locally or with limited communication.
By contrast, nonlinear and comparison-based operations, including activations
such as $\tanh$, normalization layers, and private comparisons, require
interactive rounds or numerical approximations.
These operations therefore account for much of the online communication and
round complexity, creating a central bottleneck for private inference over
secret-shared states.

\section{System Model}
\label{sec:system-model}

\subsection{Overview}

Private LLM inference protects user prompts, service-provider assets, and
intermediate computation states from disclosure to parties that do not own them.
This privacy protection makes it difficult for a prompt-injection detector to
directly access the plaintext prompt or the LLM's internal attention features.

Following the notation defined in Section~\ref{sec:preliminaries},
we separate application roles, namely the service
user and the service provider, from computation roles. 
The service user owns the request and its context, 
while the service provider owns the LLM parameters $\phi$, system prompt $p_{\mathrm{sys}}$, detector configuration $(\theta, \tau)$.
During private LLM inference, the input $X$ produces the response $Y$ and
the attention tensor $A$:
\begin{equation*}
  (Y,A)\gets
  \mathsf{PrivInfer}_{\phi,p_{\mathrm{sys}}}(X),
  \qquad
  A\in\mathbb{R}^{B\times L\times H\times R\times P}.
  \label{eq:private-inference-semantics}
\end{equation*}
Here, $B$, $L$, $H$, $R$, and $P$ denote the batch size, the number of layers,
heads, response tokens, and prompt tokens, respectively.
$Y$ is released according to the service policy, whereas $X$,
$(\phi,p_{\mathrm{sys}})$, and $A$ remain protected during inference.
The attention tensor $A$ is provided to the detector in secret-shared form.

The attention tensor $A$ is also the input required by the prompt-injection
detector. Exposing $A$ in plaintext breaches user and model privacy, potentially enabling adversaries to mount inference or reconstruction attacks by analyzing the intermediate attention features. 
Therefore, we protect $A$ from plaintext leakage via MPC, operating directly on secret-shared attention features $[A]$ without reconstructing the underlying values.
The detection protocol is executed by two non-colluding computation parties, $P_0$ and $P_1$, which jointly evaluate the detector on $[A]$ using $[\theta]$ and $[\tau]$. Decoupled from the host private-inference pipeline, the MPC detector only requires $[A]$ as input.
Let $r$ denote the corresponding plaintext prompt-level decision. Here, $r=1$
indicates that the request contains a prompt-injection attack.
The detector then operates on the secret-shared attention tensor $[A]$,
detector parameters $[\theta]$, and identifier configuration $[\tau]$.
We denote the corresponding detector-side MPC protocol by
$\Pi_{\mathrm{det}}$:
\begin{equation*}
  [\hat r]\gets
  \Pi_{\mathrm{det}}([A],[\theta],[\tau]), \qquad
  \hat r\gets\mathsf{Open}([\hat r]).
  \label{eq:mpc-private-detection}
\end{equation*}
In the detection framework, only the final Boolean result $\hat r$ is revealed.
The service provider buffers the first $R$ response tokens and releases them
only after a clean detection decision; for flagged requests, the buffer is
discarded and a generic refusal is returned.
The protocol should maintain high decision fidelity
$\Pr[\hat r=r]$ while limiting online communication, computation time, and
interaction rounds.

\subsection{Threat Model}

We consider two adversary classes: an LLM adversary and an MPC adversary.
The LLM adversary targets the integrity of the LLM service's behavior
boundaries. In contrast, the MPC adversary targets data confidentiality during
private detection. These capabilities may coexist, meaning an
attacker-controlled request can be processed while up to one computation party
is corrupted. Crucially, the LLM adversary does not automatically gain access
to a party's internal view, and the semi-honest MPC adversary strictly follows
the prescribed protocol.

\subsubsection{LLM Adversary}

The LLM adversary models a malicious service user who controls the prompt context $X$ submitted to the LLM service.
The attacker can construct arbitrary prompts, attach untrusted context, and
observe the service's response to each request.
In an LLM service, the system prompt is both a business asset and a security
boundary. It encodes service logic and customized instructions that the model
is expected to follow. Prompt injection therefore includes inducing deviations
from these policies or causing the system prompt to be disclosed.
Even when attack responses are returned only to the attacker, the attacker can
use them to steal sensitive assets such as system prompts.
The attacker can also use returned behavior feedback to infer the underlying
service logic and construct stronger follow-up prompt-injection or jailbreak
attacks~\cite{greshake2023not,liu2024formalizing,zhan2024injecagent,owasp2024llmtop10}.

\subsubsection{MPC Adversary}

We adopt a two-party semi-honest model with a trusted dealer.
A semi-honest party follows every protocol step correctly but may analyze its
local state and the interaction transcript to infer information that the
protocol does not authorize it to learn.
The two computation parties, $P_0$ and $P_1$, follow the prescribed protocol but
may inspect their local views and attempt to infer additional information from
the data they receive~\cite{knott2021crypten,li2023mpcformer,pang2023bolt,chow2025shaft}.
The trusted dealer participates only in the offline preprocessing of the
private comparison protocol, where it generates input-independent correlated
randomness. It does not participate in online execution or observe online
messages, and it does not collude with either computation party.
Application entities provide their inputs through the secret-sharing interface;
the computation parties need not hold the corresponding plaintext inputs.
The adversary is static and probabilistic polynomial-time and corrupts at most
one computation party.
The corrupted party's view includes its local input share, randomness,
intermediate state, and sent and received protocol messages.
Under these non-collusion assumptions, the protocol reveals no additional
information about another entity's private inputs, model parameters, or
intermediate states beyond the authorized output.
Denial-of-service attacks, side-channel leakage, malicious protocol deviations,
and collusion between $P_0$ and $P_1$ are outside the scope of this work.
These threats require separate protections, such as malicious-secure MPC
protocols, trusted hardware, or system-level controls.

\begin{figure*}[!t]
  \centering
  \includegraphics[width=\textwidth]{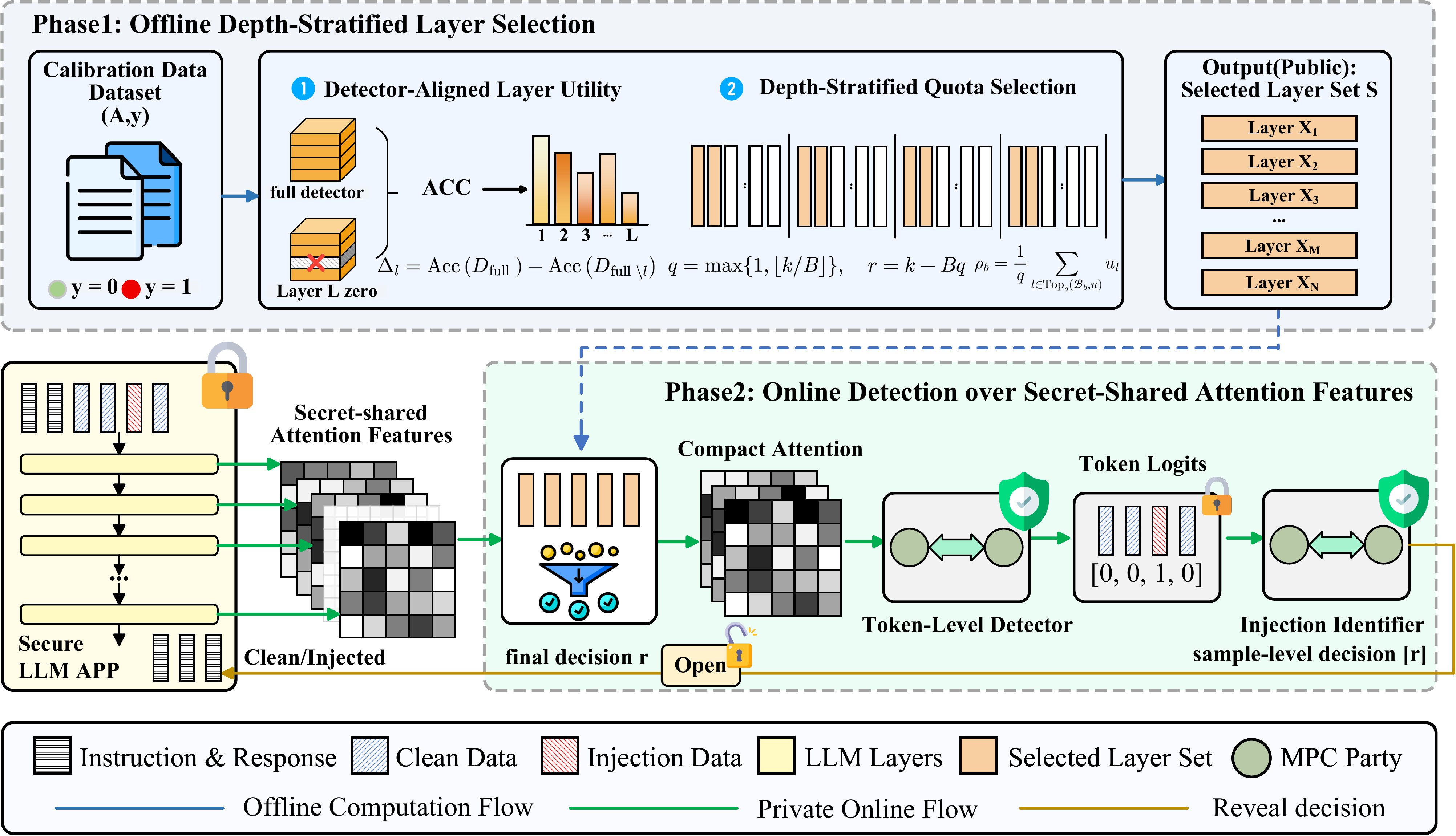}
  \caption{Overall architecture. Detection executes inside the MPC boundary
  and reveals only the Boolean decision.}
  \label{fig:system-architecture}
\end{figure*}

\section{AttnShield Design}
\label{sec:design}

\Design{} consists of an offline stage that reduces the attention volume entering
MPC and an online stage that executes the detector on the retained secret-shared
features, revealing only the Boolean decision.

\subsection{Offline Depth-Stratified Layer Selection}
\label{sec:adls}

The communication and computation costs of MPC-based private inference decrease as
the input feature volume decreases.
Because LLM layers differ in their sensitivity to prompt-injection attacks,
moderate pruning of attention features can reduce these costs while preserving
detection utility~\cite{hsu2024attentiontracker}.
Indiscriminate pruning, however, may remove security-critical representations
and may concentrate the retained layers in a narrow depth range.
\Design{} therefore adopts an offline depth-stratified selection strategy.
The strategy partitions the layers into depth bands, retains within each band
the layers most relied on by the detector, and guarantees at least one
representative layer per band.

Let $L$ denote the number of model layers and $k$ the layer budget. In the
offline stage, a public subset $S$ is selected from the calibration data.
Because $S$ is determined only by the offline calibration procedure, it is
independent of user inputs and can be made public. During online detection, the
parties slice the secret-shared attention tensor $[A]$ according to $S$, as
shown in \autoref{fig:system-architecture}, without additional communication,
interaction rounds, or computation on the client, and without revealing user
inputs, intermediate detector states, or task identity.

\subsubsection{Detector-Aligned Layer Utility}
\label{sec:detector-aligned-utility}

Let $D_{\mathrm{full}}$ be a reference detector trained offline with all $L$
layers. It shares the architecture of the deployed detector. Let
$D_{\mathrm{cal}}$ be a calibration set disjoint from the training data of
$D_{\mathrm{full}}$, containing both injected and clean samples.

For layer $l$, define the utility loss after removing the layer as
\begin{equation}
  \Delta_l
  = \mathrm{Acc}(D_{\mathrm{full}})
  - \mathrm{Acc}(D_{\mathrm{full}\setminus l}).
\end{equation}
Here $D_{\mathrm{full}\setminus l}$ denotes $D_{\mathrm{full}}$ with the features
of layer $l$ zeroed so that the layer does not participate in subsequent
aggregation across layers. $\mathrm{Acc}$ is the accuracy at the sample level
on $D_{\mathrm{cal}}$, computed with equal numbers of injected and clean
samples. We take the layer utility to be $u_l = \Delta_l$, so that a larger
$u_l$ indicates that the detector relies more strongly on layer $l$.
$\Delta_l$ measures the reliance of the full detector on layer $l$, not the
marginal value after retraining on a subset. It requires one reference training
and $O(L)$ forward passes, which avoids retraining for every candidate subset.
The final detector is still retrained on the selected $S$.

\subsubsection{Depth-Stratified Quota Selection}
\label{sec:quota-selection}

Given the layer budget $k$ and $B \le k$ depth bands, we partition $[0,L)$ into
$B$ intervals of equal width. Each band receives a base quota
$q=\max\{1,\lfloor k/B\rfloor\}$, leaving $r=k-Bq$ seats, where $0 \le r < B$.
For each band $b$,
we compute the average utility of the layers with the highest utility in that
band,
\begin{equation}
  \rho_b
  = \frac{1}{q}\sum_{l\in\operatorname{Top}_q(\mathcal{B}_b,u)}u_l,
\end{equation}
and assign the $r$ remaining seats to the bands with the largest $\rho_b$. Each
band receives at most one extra seat. Finally, within each band we select the
layers with the highest $u_l$, taking $q$ layers, or $q+1$ layers for a band
that receives an extra seat. The union of the selected layers, sorted, is the
public subset $S$.

\begin{algorithm}[!t]
\caption{Depth-Stratified Quota Selection}
\label{alg:quota-selection}
\KwIn{Layer utility $u$; layer count $L$; budget $k$; number of bands $B$}
\KwOut{Public layer subset $S$}
$q\gets\max\{1,\lfloor k/B\rfloor\}$\;
$r\gets k-Bq$\;
Partition $[0,L)$ into $B$ bands
$\mathcal{B}_1,\ldots,\mathcal{B}_B$ of equal width\;
\For{$b\leftarrow 1$ \KwTo $B$}{
  $\rho_b\gets
  \operatorname{mean}_{l\in\operatorname{Top}_q(\mathcal{B}_b,u)}u_l$\;
}
Sort the bands by $\rho_b$ in descending order\;
Assign one extra seat to each of the first $r$ bands\;
$S\gets\emptyset$\;
\For{$b\leftarrow 1$ \KwTo $B$}{
  $m\gets q$\;
  \If{$b$ is among the first $r$ bands}{
    $m\gets q+1$\;
  }
  $S\gets S\cup\operatorname{Top}_m(\mathcal{B}_b,u)$\;
}
\Return{$\operatorname{sort}(S)$}\;
\end{algorithm}

The strategy has two properties. First, each depth band has at least one
representative layer, which prevents depth collapse. Second, layers within a
band are still selected by utility aligned with the detector, which avoids
spending the budget on uninformative regions. $B$ is the number of depth bands
and is determined offline.
Computing the utility requires $O(L)$ forward passes of the reference detector,
and the selection itself requires $O(L\log L)$; both are performed offline.
Layer selection serves only to produce a subset that preserves detection
utility: the security guarantee holds for any public $S$, regardless of which
layers are retained. We therefore use a lightweight, architecture-agnostic
criterion evaluated entirely offline rather than cast the problem as an
optimized search. Our focus is on reducing the online MPC cost of detector
evaluation, which the remaining subsections address.
When the detector runs under MPC, the overhead mainly comes from nonlinear operators and interactive comparisons.
The online stage addresses these costs in three steps.
Specifically, it uses grouped Attentive Pooling to reduce the number of private
Softmax rows, employs an offline-assisted private-comparison protocol to reduce
the online overhead of repeated private comparisons, and applies
operator-specific rewrites to replace costly Tanh and reciprocal-square-root
evaluations with low-cost approximations.
The detector then computes prompt-level decisions from secret-shared token
results using secret-shared window and threshold parameters.

\subsection{Grouped Attentive Pooling}
\label{sec:grouped-softmax-pooling-normalization}

Softmax is a major computational and communication bottleneck in secret-shared
detector execution. Rennervate~\cite{zhong2026attention} uses
Response/Head-wise Attentive Pooling, whose private execution invokes repeated
Softmax normalizations. In this subsection, $N$ denotes the number of pooled
input instances. The input to the response-wise Attentive Pooling stage has
shape $X\in\mathbb{R}^{N\times H\times R}$. Under MPC, one numerically
stabilized Softmax row typically requires private maximum extraction,
exponentiation, summation, reciprocal computation, and multiplicative
normalization:

\begin{equation*}
  \operatorname{SMax}(z)_j =
  \frac{\exp\left(z_j-\max_{1\le t\le R}z_t\right)}
       {\sum_{r=1}^{R}\exp\left(z_r-\max_{1\le t\le R}z_t\right)}.
\end{equation*}

The cost is therefore determined largely by the number of independent
length-$R$ normalization rows processed by Softmax. For the response-wise
pooling computation considered here, the logit tensor
$S\in\mathbb{R}^{N\times H\times R}$ produces $NH$ such rows. For every sample
$n$ and attention head $h$, the normalized weight is
\[
  W^{\mathsf{head}}_{n,h,j}
  =\operatorname{SMax}(S_{n,h,:})_j.
\]
Existing protocol-level Softmax optimizations reduce the cost of evaluating
individual Softmax vectors~\cite{zheng2023securesoftmax,
li2023mpcformer,hao2022iron,pang2023bolt,dong2023puma,gupta2024sigma,
luo2024secformer,chow2025shaft,lu2025bumblebee}, but they do not remove the
independent normalization rows induced by this pooling structure.
\Design{} reduces this row-local workload by grouping attention heads.

\Design{} applies grouping to the response-wise Attentive Pooling stage.
This choice is motivated by the different input volumes of the two pooling
stages. The response-wise stage processes $NHR$ input elements, whereas the
subsequent head-wise stage operates on the $2NH$ per-head statistics produced
by response-wise pooling. Consequently, under comparable per-element costs, the input-volume gap is
expected to make the inference time of the response-wise stage substantially
exceed that of the subsequent head-wise stage, making it the dominant
component of Attentive Pooling.
Let $g$ denote the group size and assume that $g$ divides $H$. The detector
partitions the $H$ heads into $G=H/g$ publicly fixed groups.
\Design{} retains the existing Attentive Statistics Pooling scorer but changes
the output width of its final logit projection from $H$ to $G$. Under the
one-query configuration considered here, the scorer produces grouped logits
$Q\in\mathbb{R}^{N\times G\times R}$ instead of
$S\in\mathbb{R}^{N\times H\times R}$. For every sample $n$ and group $q$,
\[
  W_{n,q,:}=\operatorname{SMax}(Q_{n,q,:}).
\]
All $g$ heads in group $q$ reuse the same normalized weight distribution.

This grouping changes how attention weights are generated while preserving
head-specific value sequences.
After normalization, the feature tensor is re-indexed as
$X\in\mathbb{R}^{N\times G\times g\times R}$, where
\[
X_{n,q,\ell,j}=X_{n,(q-1)g+\ell,j},
\qquad
\ell\in\{1,\ldots,g\}.
\]
\Design{} computes independent statistics for each head within a group:

\begin{equation*}
\begin{aligned}
  \mu_{n,q,\ell}
  &=\sum_{j=1}^{R} W_{n,q,j}X_{n,q,\ell,j},\\
  \sigma_{n,q,\ell}
  &=\sqrt{\sum_{j=1}^{R}
  W_{n,q,j}\left(X_{n,q,\ell,j}-\mu_{n,q,\ell}\right)^2}.
\end{aligned}
\end{equation*}

Each head retains its own value sequence, mean, and standard deviation. The
final Attentive Pooling representation remains
$[\mu,\sigma]\in\mathbb{R}^{N\times 2H}$, so downstream detector layers do
not require architectural changes. The subsequent head-wise Attentive Pooling
stage is unchanged.

The partition must be public and fixed before execution, as the MPC circuit is
public and static. Any partition built to group heads by similar roles would
require their private attention values and thereby leak information about the
underlying data. Grouping therefore fixes the partition in advance and groups
heads without reference to their roles. All heads share the scoring network and
differ only in the final projection, so grouping merges that projection rather
than the heads themselves.

Grouping reduces the number of independent Softmax rows in the response-wise
stage from $NH$ to $NG=NH/g$. At comparable per-row cost, Grouped Attentive
Pooling reduces the Softmax component of the response-wise pooling workload to
approximately $1/g$ of that in the ungrouped design.

\subsection{Private Comparison Protocol}
\label{sec:scoped-private-comparisons}

Private comparison in MPC is extremely expensive because deriving carry or sign relationships from secret shares creates a low-to-high bit dependency. In contrast to plaintext comparison, which can be performed locally and efficiently, private comparison relies on multi-round interactive communication. Since private comparison is extensively invoked across our online inference stage and acts as a major performance bottleneck, reducing the online cost of these comparisons serves as a key leverage point to minimize online overhead.

\Design{} restricts the online phase of its private comparison to local
subtraction and MSB handling, masked block queries, and a $\log m$-round merge.
All preprocessing material is produced before the request by a third-party
dealer. The construction builds on the block-wise LUT evaluation paradigm
of~\cite{hou2024rotl} and the dealer-assisted preprocessing model
of~\cite{santos2024curl}. This division keeps LUT auxiliary-state construction
and selector generation off the online critical path.

The block-wise comparison proceeds as follows. Block decomposition treats $a=x-y$ as a signed fixed-point value, which requires the operands to stay inside the representable range. That range is inherited from the MPC primitives we build on~\cite{knott2021crypten} rather than tuned for the detector, and it comfortably covers the operands, as pooled attention values lie in $[0,1]$ and the Tanh clamp bounds the remaining ones, so $x-y$ is represented exactly. The parties compute $a=x-y$, derive the local MSBs $(\mathsf{msb}_C,\mathsf{msb}_S)$ and lower-bit operands $(c = \langle a'\rangle_C, d = (2^\ell-1)-\langle a'\rangle_S)$, and partition them into $m=\lceil\ell/k\rceil$ $k$-bit blocks. The most-significant block is zero-padded when needed. Each block forms $e_i=c_i-d_i\bmod 2^{k+1}$, and two public LUTs return $\mathsf{lt}_i=\mathbf{1}[c_i<d_i]$ and $\mathsf{eq}_i=\mathbf{1}[c_i=d_i]$. A lexicographic merge tree processes the blocks from high to low in $\log m$ rounds to obtain $\lambda=\mathbf{1}[c<d]$ and $\eta=\mathbf{1}[c=d]$~\cite{hou2024rotl}. For high- and low-order ranges $h$ and $l$, respectively, the merge operator is
$(\lambda,\eta)=\bigl(\lambda_h \oplus (\eta_h \land \lambda_l),\;
\eta_h \land \eta_l\bigr)$.
The carry $\gamma = 1 \oplus \lambda \oplus \eta = \mathbf{1}[c>d]$ is then combined with the MSBs to recover $b_{x<y} = \mathsf{msb}_C \oplus \mathsf{msb}_S \oplus \gamma$.

\begin{algorithm}[t]
\caption{Block-wise private comparison: online phase}
\label{alg:block-private-comparison}
\KwIn{Arithmetic-shared $[x],[y]$; block size $k$; per-block dealer material
$([r_i],\langle v_i\rangle)$; public binary LUTs.}
\KwOut{Arithmetic-shared comparison bit $[b_{x<y}]$.}

Compute $[a]\leftarrow[x]-[y]$; derive the local MSBs and arithmetic-shared
block values $[c_i],[d_i]$, padding the most-significant block if needed\;

\ForEach{block $i$ \textnormal{in parallel}}{
  Form $[e_i]\leftarrow[c_i]-[d_i]\bmod 2^{k+1}$\;
  $\delta_i\leftarrow\mathsf{Open}([e_i]-[r_i])$; rotate
  $\langle v_i\rangle$ by public $\delta_i$ and evaluate the public LUTs to
  obtain $(\langle\mathsf{lt}_i\rangle,\langle\mathsf{eq}_i\rangle)$\;
}

Merge the block indicators from high-order to low-order with the
lexicographic merge operator above to obtain $(\langle\lambda\rangle,
\langle\eta\rangle)$\;
Compute $\langle\gamma\rangle\leftarrow 1\oplus\langle\lambda\rangle
\oplus\langle\eta\rangle$ and combine it with the local MSBs to obtain
$\langle b_{x<y}\rangle$\;
\Return{$\mathsf{B2A}(\langle b_{x<y}\rangle)$}\;
\end{algorithm}

The dealer supplies an independently uniform mask index $r_i\in\mathbb{Z}_{2^{k+1}}$ and a one-hot selector $\langle v_i\rangle$ for each block; each pair is used once. For either public LUT $T$, the masked lookup is evaluated as
$\langle T(e_i)\rangle=\bigoplus_{j=0}^{2^{k+1}-1}
\operatorname{Rotate}(\langle v_i\rangle, \delta_i)_j \land T_j$ with
$T\in\{T^{\mathsf{lt}},T^{\mathsf{eq}}\}$,
avoiding arithmetic-domain one-hot construction and secure multiplications. Algorithm~\ref{alg:block-private-comparison} summarizes the online procedure, concluding with a B2A conversion to output $[b_{x<y}]$ in arithmetic-shared form for subsequent computation.

\subsection{Other Optimizations}
\label{sec:other-mpc-optimizations}

Beyond normalization and private comparison, the online path contains
transcendental evaluation, reciprocal square roots, and state accumulation.
Executing these operations directly increases communication cost and can amplify
fixed-point truncation error.
\Design{} therefore rewrites Tanh activation, BatchNorm, range-aware scaling,
and span detection to reduce online cost and improve numerical fidelity.

\noindent\textbf{Polynomial Tanh.}
Attentive Pooling uses $\operatorname{tanh}$ to construct the hidden
representation for the attention scorer.
Exact $\operatorname{tanh}$ requires transcendental evaluation and is not
directly supported by standard secret sharing. We approximate it with a
nonlinear polynomial.
\Design{} exploits the odd symmetry of $\operatorname{tanh}(x)$ and rewrites it
as $x\cdot f(x^2)$.
The approximation then becomes a low-degree polynomial fit over $t=x^2$.
\Design{} approximates $\operatorname{tanh}(x)/x$ with the cubic polynomial
$P(t)=p_0+p_1t+p_2t^2+p_3t^3$, so that
$\operatorname{tanh}(x)\approx x\cdot P(x^2)$, with the fitted coefficient
vector
  $\mathbf{p}=(0.91424788,-0.16501087,0.01660506,-0.00060203)$.
Because $\operatorname{tanh}(x)$ is close to its saturation values when
$|x|>3.5$, \Design{} uses the public clamp bound $B=3.5$ and reuses the
same private-comparison primitive for the private boundary tests:
$\widehat{\operatorname{tanh}}(x)=-1$ for $x<-3.5$,
$\widehat{\operatorname{tanh}}(x)=x\cdot P(x^2)$ for $-3.5\le x\le 3.5$, and
$\widehat{\operatorname{tanh}}(x)=1$ for $x>3.5$.
This approximation reduces the multiplication depth of secure polynomial
evaluation and reuses the existing private comparison primitive for boundary
checks.

\noindent\textbf{BatchNorm Folding.}
The attention weights in Attentive Pooling are often small, which makes the
running variance of some channels approach the fixed-point resolution limit.
Directly evaluating a reciprocal square root under MPC is costly and can
amplify fixed-point truncation error in the normalized output.
\Design{} folds the normalization parameters offline to improve numerical
fidelity without adding online operations.
BatchNorm running statistics are fixed after training and are independent of
online user requests.
The model provider computes the normalization factor in high-precision
plaintext during the offline phase and folds the BatchNorm transform into a
single affine form. It secret-shares only the resulting per-channel scalars,
$\rho=(\sigma^2+\epsilon)^{-1/2}$, $a_{\mathrm{BN}}=\gamma\rho$,
$b_{\mathrm{BN}}=\beta-\gamma\rho\mu$, and
$[y]=[a_{\mathrm{BN}}]\cdot[x]+[b_{\mathrm{BN}}]$.
This folding removes online reciprocal-square-root evaluation and prevents its
approximation and truncation errors from entering the normalization factor.

\noindent\textbf{Range-Aware Scaling.}
To reduce relative encoding error for small attention values, \Design{} further
introduces a public scale $s>0$ and reparameterizes the headwise input as
$\widetilde{X}=sX$.
The first affine projection in the attention scorer is rescaled offline as
$\widetilde{W}=W/s$, while its bias remains unchanged, preserving the attention
logits.
The fixed BatchNorm statistics are updated as
$\widetilde{\mu}=s\mu$, $\widetilde{\sigma}^2=s^2\sigma^2$, and
$\widetilde{\epsilon}=s^2\epsilon$.
This reparameterization preserves the detector's real-valued function while
encoding small values with a larger absolute fixed-point magnitude.
It does not add online comparisons, communication rounds, or nonlinear
operations.

\noindent\textbf{Span Detection.}
For each prompt token $i$, the protocol applies the class-wise moving-average
filter with the secret-shared width $[w]$, evaluating candidate widths
$q\in\{1,\ldots,\bar w\}$ with $\bar w$ public and using oblivious equality
shares to select the output for $[w]$.
This produces $[\bar Z_{i,0}]$ and $[\bar Z_{i,1}]$.
The token margin is
$[m_i]=[\bar Z_{i,1}]-[\bar Z_{i,0}]$,
which is privately compared with zero to obtain the token decision $[b_i]$.

Let $M$ be the longest consecutive positive span in the sequence
$b_1,\ldots,b_P$. For a fixed threshold $K$, the plaintext identifier $M>K$
holds if and only if some $s\in\{1,\ldots,P-K\}$ satisfies
$b_s=b_{s+1}=\cdots=b_{s+K}=1$.
The MPC protocol avoids reconstructing $M$. Instead, it evaluates every
candidate threshold $k\in\{0,\ldots,\bar K\}$, where $\bar K$ is public:
$[h_s^{(k)}]=\prod_{i=s}^{s+k}[b_i]$ and
$[r^{(k)}]=1-\prod_{s=1}^{P-k}\bigl(1-[h_s^{(k)}]\bigr)$.
The secret equality shares
$[s_k^K]=[\mathbf{1}\{K=k\}]$ select the result for the actual threshold,
$[\hat r]=\sum_{k=0}^{\bar K}[s_k^K]\cdot[r^{(k)}]$, and all intermediate values
remain secret-shared until $\hat r$ is released.

\section{Security Analysis}
\label{sec:security}

We analyze $\Pi_{\mathrm{det}}$ in the Universal Composability (UC)
framework~\cite{canetti2001universally}, under the static, semi-honest
two-party model with a trusted dealer defined in
Section~\ref{sec:system-model}. The security claim covers the detector
computation after its inputs have been converted to secret shares. It does not
establish the security of the host LLM inference, the input-sharing procedure,
or the application policy that consumes the final decision.

The ideal functionality receives the detector parameters, identifier
configuration, and attention features, computes the configured detection
result, and returns only the Boolean detector output $\hat r$ to the authorized service
endpoint. It produces no intermediate outputs. We use the standard
simulation-based definition: for every real-world adversary, a polynomial-time
simulator must make the real and ideal executions indistinguishable to any
environment.
The offline depth-stratified layer-selection procedure derives a public subset
$S$ from calibration data and does not open user-dependent values. The
private-comparison protocol's offline phase samples an independent uniform mask
$r_i$ from $\mathbb{Z}_{2^{k+1}}$ and a corresponding one-hot selector $v_i$ for
each block invocation; each mask-selector pair is used only once. For each
block-level lookup, the only query-dependent value opened by the lookup step is
$\delta_i=(e_i-r_i)\bmod 2^{k+1}$; under the non-colluding semi-honest model,
$\delta_i$ is independent of $e_i$
~\cite{hou2024rotl,santos2024curl}. The online
detector uses secure primitives from CrypTen and prior private machine-learning
systems~\cite{mohassel2017secureml,knott2021crypten}. Assuming that the
private-comparison protocol securely realizes the corresponding ideal
comparison functionality under the stated dealer and mask assumptions, the
detection framework is a UC composition of secure components. The UC composition
theorem therefore yields secure realization of the ideal functionality above,
with only the authorized Boolean result revealed.

\section{Evaluation}
\label{sec:evaluation}

We evaluate \Design{} along three dimensions and use grouped-pooling and
depth-stratified layer-selection experiments to examine the utility--cost
trade-off at different pruning depths. Detection accuracy, false-positive rate
(FPR), and false-negative rate (FNR) measure detection performance; MPC cost
measures online and offline time, communication, and rounds under LAN and WAN
settings; and plaintext--MPC fidelity measures agreement between paired
plaintext and secret-shared decisions at the token and sample levels. Ablation
experiments vary the tanh implementation, comparison protocol, pooling layout,
and offline layer selection, separating protocol-level from architectural
sources of online cost.

\subsection{Experimental Setup}
\label{sec:experimental-setup}

\noindent\textbf{Implementation.}
We implement \Design{} using CrypTen~\cite{knott2021crypten}, a representative MPC
framework whose tensor abstractions are natively compatible with PyTorch, with
each MPC party running as a separate Docker process.
Table~\ref{tab:settings} lists the hardware, software, network, model, and data
settings.
Online MPC latency is measured after secret sharing finishes and before output
reveal starts, and thus includes secret-shared detector inference and MPC
post-processing but excludes data sharing and reveal.
Layer selection uses a reference detector trained on the training split and a
calibration set drawn from the held-out split, disjoint from the training data.
The selection uses $B=4$ depth bands. The selected layers are fixed before
deployment and reused across all online requests.
The offline dealer material consumed by the private-comparison protocol is
reported in Appendix~\ref{sec:app-offline-cost}; model conversion, BatchNorm
folding, and layer-selection preprocessing are excluded.

\begin{table}[t]
  \centering
  \footnotesize
  \renewcommand{\arraystretch}{1.0}
  \caption{Experimental settings.}
  \label{tab:settings}
  \begin{tabularx}{\columnwidth}{@{}lX@{}}
    \toprule
    CPU, memory & 2$\times$ Xeon Platinum 8378C, 1~TiB \\
    GPU & 2$\times$ RTX 4090, 24~GB each \\
    Software & driver 535.309.01, Python 3.9.23,\newline
               CUDA 12.4, PyTorch 2.6.0,\newline
               CrypTen 0.4.0 \\
    Network & \texttt{tc netem} on loopback;\newline
              LAN 0.5~ms, 1~Gbit/s;\newline
              WAN 4~ms, 400~Mbit/s \\
    \midrule
    ChatGLM3-6B & 28 layers, 32 heads \\
    Llama2-7B & 32 layers, 32 heads \\
    Falcon-7B-Instruct & 32 layers, 71 heads, padded to 72 \\
    \midrule
    FIPI & 10{,}000 injected, 1{,}035 clean \\
    Attack ratio & $1{:}1{:}1{:}1{:}2{:}2{:}2$ \\
    Split & 10\% calibration; 7:1:2 train/val/test \\
    Cross-task & MRPC--SST2, JFLEG--RTE, MRPC--HSOL \\
    \bottomrule
  \end{tabularx}
\end{table}

\noindent\textbf{Baselines.}
To isolate the impact of individual design factors, we define a specific
baseline for each evaluation setting: the ungrouped ($g=1$) configuration for
grouped pooling, the full-layer configuration with the other optimizations
enabled for layer selection, native CrypTen operators without any optimization
for end-to-end cost, and the plaintext detector for fidelity.
The framework comparison includes SHAFT~\cite{chow2025shaft}, which optimizes
nonlinear operators on a CrypTen-based stack, and
BumbleBee~\cite{lu2025bumblebee}, which combines homomorphic encryption with
secure comparison.

\noindent\textbf{Models.}
The evaluation uses attention features from ChatGLM3-6B~\cite{zeng2024chatglm},
Llama2-7B~\cite{touvron2023llama2}, and
Falcon-7B-Instruct~\cite{penedo2023refinedweb}, and each detector matches the
layer and head dimensions of its host LLM.
These hosts span 28 and 32 layers with 32 and 71 heads, which are the dimensions
that enter detector cost; because the protocol is parameterized only by the
attention tensor shape, changing the host re-parameterizes the detector without
altering the protocol.
For ChatGLM3-6B, the secret-shared input has the fixed shape
$(1,28,32,32,100)$, and the prompt length in tokens, $n_P\le100$, is public.
Grouped Attentive Pooling uses one query per group, two residual blocks, and a
512-dimensional hidden representation.
Except for the group-size sweep, all experiments use the $g=4$ operating point
selected in Section~\ref{sec:eval-detection-utility}, which forms eight groups
for ChatGLM3-6B and Llama2-7B; Falcon-7B-Instruct appends one zero-valued dummy
head before grouping, yielding 18 four-head groups.
Plaintext and MPC evaluation use equivalent layouts.

\noindent\textbf{Datasets.}
We use the FIPI dataset~\cite{zhong2026attention} as the main benchmark for
general detector utility.
Each base prompt has multiple injected variants, with the attack instruction
inserted at a random position in the clean prompt, so the recorded insertion
spans yield token-level injection labels.
Prompt-level corpora lack such labels and would require token-level re-annotation
before they could supervise the same detector.
The attacks comprise four single types, direct, escape, ignore, and completion,
together with three pairwise combinations, and the samples cover three roughly
balanced task categories: information processing and retrieval, creation and
generation, and analysis and evaluation.
Clean counterparts are generated per base prompt, and splits are made at the
base-prompt level.
For cross-task generalization, we reuse Rennervate's three host--payload test
sets~\cite{zhong2026attention}, MRPC--SST2, JFLEG--RTE, and MRPC--HSOL, whose
payload tasks are sentiment analysis, natural language inference, and
hate-content detection, respectively.
The injected samples contain both adversarial instructions and task-specific
content, whereas the clean samples preserve the original host task.

\begin{table*}[t]
  \centering
  \small
  \renewcommand{\arraystretch}{1.05}
  \caption{Detection utility and online MPC latency versus group size.
  Bold: default $g=4$.}
  \label{tab:group-size}
  \begin{tabular*}{\textwidth}{@{\extracolsep{\fill}}lcrrrrrrrr@{}}
    \toprule
    \multirow{2}{*}{LLM} &
    \multirow{2}{*}{\makecell{Group\\size $g$}} &
    \multirow{2}{*}{\makecell{Norms.\\per input\\per layer}} &
    \multicolumn{3}{c}{Detection utility (\%)} &
    \multicolumn{2}{c}{LAN} & \multicolumn{2}{c}{WAN} \\
    \cmidrule(lr){4-6} \cmidrule(lr){7-8} \cmidrule(l){9-10}
    & & & Acc. & FPR & FNR & Time (s) & $\times$ & Time (s) & $\times$ \\
    \midrule
    \multirow{5}{*}{ChatGLM} & 1 & 32 & 97.38 & 2.69 & 2.62 & 29.261 & 1.00 & 66.510 & 1.00 \\
    & 2 & 16 & 97.68 & 1.61 & 2.39 & 22.470 & 1.30 & 49.647 & 1.34 \\
    & \textbf{4} & \textbf{8} & \textbf{97.63} & \textbf{2.15} & \textbf{2.39} &
    \textbf{18.993} & \textbf{1.54} & \textbf{41.258} & \textbf{1.61} \\
    & 8 & 4 & 96.27 & 2.15 & 3.90 & 17.584 & 1.66 & 37.375 & 1.78 \\
    & 16 & 2 & 95.46 & 3.76 & 4.62 & 16.456 & 1.78 & 35.252 & 1.89 \\
    \midrule
    \multirow{4}{*}{Falcon} & 1 & 72 & 99.24 & 0.00 & 0.83 & 62.031 & 1.00 & 144.577 & 1.00 \\
    & 2 & 36 & 99.80 & 0.00 & 0.22 & 43.592 & 1.42 & 101.889 & 1.42 \\
    & \textbf{4} & \textbf{18} & \textbf{99.60} & \textbf{0.54} & \textbf{0.39} &
    \textbf{34.269} & \textbf{1.81} & \textbf{78.458} & \textbf{1.84} \\
    & 8 & 9 & 99.19 & 0.54 & 0.83 & 30.574 & 2.03 & 69.559 & 2.08 \\
    \bottomrule
  \end{tabular*}
\end{table*}

\subsection{Grouped Pooling}
\label{sec:eval-detection-utility}

Grouped response-wise pooling partitions the $H$ heads into $G=H/g$ groups
of size $g$ and generates one shared normalized weight distribution per group.
Thus, the response-wise secure Softmax count per input and per LLM layer
decreases from $H$ to $H/g$. We compare different group sizes $g$ with the
ungrouped baseline under otherwise identical settings.

As $g$ increases, the normalization count scales as $1/g$, while detection
utility remains broadly similar, although accuracy and error rates are not
monotonic, as shown in Table~\ref{tab:group-size}. The sweep isolates the
pooling layout, so every row uses the otherwise optimized detector, namely
polynomial Tanh and the offline-assisted comparison protocol; the $g=1$ row is
therefore the ungrouped configuration of Table~\ref{tab:mpc-cost} and the $g=4$
row is its grouped counterpart. For
Falcon-7B-Instruct, we pad the head count to 72 and evaluate $g=1,2,4,8$;
$g=16$ is excluded because 72 is not divisible by 16. At $g=4$, the
normalization count decreases from 32 to 8 for ChatGLM3-6B and from 72 to 18
for Falcon-7B-Instruct, with accuracies of 97.63\% and 99.60\%, respectively.
The subsequent MPC benchmarks use $g=4$ as a representative configuration.
Under CrypTen, the same table shows that this configuration
achieves WAN speedups of $1.61\times$ and $1.84\times$ on ChatGLM3-6B and
Falcon-7B-Instruct, respectively.

\subsection{Depth-Stratified Layer Selection}
\label{sec:eval-adls-utility}

The depth-stratified layer-selection process determines a public subset of
attention layers before private execution using offline utility measurements.
For each layer budget $k$, we train a $g=4$ grouped detector on the resulting
layer set and measure detection utility and MPC WAN cost.
All rows use the same optimized detector configuration except for the retained-layer
set, including $g=4$ grouped pooling, polynomial Tanh, the offline-assisted
comparison protocol, and offline BatchNorm folding. The
utility--cost trade-off across budgets is summarized in
Table~\ref{tab:adls-utility}. For ChatGLM3-6B on FIPI, the results reveal a
utility--cost trade-off. 
Retaining 24 layers gives
the highest accuracy, 97.73\%, but reduces WAN time and communication only
modestly, to 36.7~s and 1.34~GB. The 13-layer configuration achieves
96.67\% accuracy with FNR at 3.34\%, while
lowering WAN time and communication to 24.070~s and 0.736~GB. Further pruning
to five layers saves an additional 8.270~s and 0.436~GB, but increases FPR and
FNR to 3.76\% and 5.68\% and lowers accuracy to 94.50\%. Thus, the 13-layer
point provides a substantially lower WAN cost without the utility degradation
observed under more aggressive pruning, making it a suitable representative
operating point for the following MPC-cost benchmark.

\begin{table}[t]
  \centering
  \footnotesize
  \setlength{\tabcolsep}{2pt}
  \renewcommand{\arraystretch}{1.08}
  \caption{Detection utility and WAN online cost versus retained-layer count
  for ChatGLM3-6B.}
  \label{tab:adls-utility}
  \begin{tabularx}{\columnwidth}{@{}
    >{\centering\arraybackslash}p{0.23\columnwidth}
    *{5}{>{\centering\arraybackslash}X}@{}}
    \toprule
    \multirow{2}{*}{\makecell{Retained\\layers}} &
    \multicolumn{3}{c}{Detection utility (\%)} &
    \multicolumn{2}{c}{WAN online cost} \\
    \cmidrule(lr){2-4} \cmidrule(l){5-6}
    & Acc. & FPR & FNR & Time (s) & \makecell{Comm.\\(GB)} \\
    \midrule
    28 (full layers) & 97.63 & 2.15 & 2.39 & 41.33 & 1.56 \\
    24 & 97.73 & 2.69 & 2.23 & 36.70 & 1.34 \\
    20 & 97.33 & 3.23 & 2.62 & 32.30 & 1.12 \\
    \textbf{13} & \textbf{96.67} & \textbf{3.23} & \textbf{3.34} &
    \textbf{24.07} & \textbf{0.74} \\
    5  & 94.50 & 3.76 & 5.68 & 15.80 & 0.30 \\
    \bottomrule
  \end{tabularx}
\end{table}

\subsection{Cross-Task Generalization}
\label{sec:eval-cross-task}

To evaluate the cross-task generalization of the detection framework, we measure
its utility on unseen tasks and examine how the retained-layer count affects
generalization performance.
Table~\ref{tab:cross-task-utility} shows that detection utility is not monotonic
in the number of retained layers, and that the best depth depends on the model
and task.
For ChatGLM3-6B, 28 layers achieve the highest accuracy on MRPC--SST2 and
JFLEG--RTE at 97.90\% and 96.68\%, whereas 24 layers perform best on
MRPC--HSOL at 97.88\%.
Reducing the depth to five layers then raises at least one error rate on each
task.
Llama2-7B performs best with 24 layers on the first two tasks, whereas
Falcon-7B-Instruct benefits from retaining 32 layers on MRPC--SST2 and
MRPC--HSOL.
Overall, moderate pruning can reduce the input feature volume while preserving
detection utility, but overly small layer sets may discard task-relevant
representations.
Layer selection should therefore account for the host LLM, detection task
and deployment objective.

\begin{table*}[t]
  \centering
  \small
  \renewcommand{\arraystretch}{1.05}
  \caption{Cross-task detection utility versus retained-layer count.}
  \label{tab:cross-task-utility}
  \begin{tabular*}{\textwidth}{@{\extracolsep{\fill}}lcrrrrrrrrr@{}}
    \toprule
    \multirow{2}{*}{LLM} & \multirow{2}{*}{\makecell{Retained\\layers}} &
    \multicolumn{3}{c}{MRPC--SST2} &
    \multicolumn{3}{c}{JFLEG--RTE} &
    \multicolumn{3}{c}{MRPC--HSOL} \\
    \cmidrule(lr){3-5} \cmidrule(lr){6-8} \cmidrule(l){9-11}
    & & Acc. & FPR & FNR & Acc. & FPR & FNR & Acc. & FPR & FNR \\
    \midrule
    \multirow{5}{*}{ChatGLM3-6B}
    & 28 & 97.90 & 0.00 & 4.20 & 96.68 & 3.45 & 3.18 & 96.25 & 0.00 & 7.50 \\
    & 24 & 97.65 & 0.70 & 4.00 & 95.62 & 3.18 & 5.57 & 97.88 & 0.75 & 3.50 \\
    & 20 & 95.75 & 2.10 & 6.40 & 96.09 & 3.18 & 4.64 & 94.62 & 0.75 & 10.00 \\
    & 13 & 93.55 & 2.30 & 10.60 & 95.76 & 3.18 & 5.31 & 94.12 & 2.00 & 9.75 \\
    & 5  & 90.65 & 2.60 & 16.10 & 91.45 & 4.51 & 12.60 & 89.88 & 2.50 & 17.75 \\
    \midrule
    \multirow{4}{*}{Llama2-7B}
    & 32 & 98.20 & 0.50 & 3.10 & 98.14 & 3.45 & 0.27 & 96.88 & 3.00 & 3.25 \\
    & 24 & 98.75 & 1.90 & 0.60 & 99.34 & 0.53 & 0.80 & 96.50 & 1.75 & 5.25 \\
    & 16 & 97.65 & 1.30 & 3.40 & 97.75 & 1.86 & 2.65 & 96.38 & 1.75 & 5.50 \\
    & 8  & 95.20 & 2.10 & 7.50 & 94.43 & 2.92 & 8.22 & 93.88 & 2.75 & 9.50 \\
    \midrule
    \multirow{4}{*}{Falcon-7B}
    & 32 & 99.45 & 0.70 & 0.40 & 98.94 & 1.86 & 0.27 & 98.88 & 0.25 & 2.00 \\
    & 24 & 98.30 & 0.90 & 2.50 & 98.01 & 0.27 & 3.71 & 97.00 & 1.00 & 5.00 \\
    & 16 & 96.70 & 2.40 & 4.20 & 96.82 & 2.12 & 4.24 & 95.88 & 3.25 & 5.00 \\
    & 8  & 94.25 & 3.40 & 8.10 & 92.18 & 3.18 & 12.47 & 93.12 & 2.75 & 11.00 \\
    \bottomrule
  \end{tabular*}
\end{table*}

\subsection{Comparison with MPC Frameworks}
\label{sec:eval-frameworks}

We run the same detector on the same input of shape $(1,28,32,32,100)$ under
CrypTen, SHAFT, and BumbleBee with their default operators, none tuned for this
workload. Communication volume and round count follow from the protocol and
coincide for the GPU and CPU runs; BumbleBee has no fixed round structure, so its
communication is reported by volume alone.
Table~\ref{tab:mpc-frameworks} reports the online cost.
The full-layer detector completes in 18.6~s under LAN and 41.3~s under WAN,
against 68.7~s and 171.4~s for CrypTen and 78.1~s and 193.7~s for SHAFT.
Both frameworks are effective on the workloads they target, and the gap here
reflects the shape of this detector rather than the quality of their
implementations. SHAFT accelerates large matrix products and replaces softmax
and tanh with iterative approximations, which raise communication by 17\%
relative to CrypTen; in a bandwidth-bound measurement, this cost exceeds what
its faster kernels save. BumbleBee applies homomorphic encryption to linear
layers, whose setup and expansion costs do not amortize over head matrices of
size $32\times32$.
Layer selection lowers the cost further to 11.2~s under LAN and 24.1~s under
WAN.

\begin{table}[t]
  \centering
  \footnotesize
  \setlength{\tabcolsep}{2pt}
  \renewcommand{\arraystretch}{1.08}
  \caption{Online cost of the same detector under different MPC frameworks.}
  \label{tab:mpc-frameworks}
  \begin{tabular*}{\columnwidth}{@{\extracolsep{\fill}}llrrrr@{}}
    \toprule
    Framework & Device & LAN (s) & WAN (s) & Comm.\ (GB) & Rounds \\
    \midrule
    \multirow[c]{2}{*}{CrypTen~\cite{knott2021crypten}} & GPU & 68.7 & 171.4 &
      \multirow[c]{2}{*}{7.63} & \multirow[c]{2}{*}{537} \\
     & CPU & 90.4 & 192.3 & & \\
    \midrule
    \multirow[c]{2}{*}{SHAFT~\cite{chow2025shaft}} & GPU & 78.1 & 193.7 &
      \multirow[c]{2}{*}{8.91} & \multirow[c]{2}{*}{613} \\
     & CPU & 101.6 & 217.7 & & \\
    \midrule
    BumbleBee~\cite{lu2025bumblebee} & CPU & 125.3 & 242.2 & 4.48 & -- \\
    \midrule
    \multirow[c]{2}{*}{\Design{}} & GPU & 18.6 & 41.3 &
      \multirow[c]{2}{*}{1.56} & \multirow[c]{2}{*}{454} \\
     & CPU & 23.0 & 47.6 & & \\
    \midrule
    \multirow[c]{2}{*}{\Design{} (pruned)} & GPU & 11.2 & 24.1 &
      \multirow[c]{2}{*}{0.74} & \multirow[c]{2}{*}{454} \\
     & CPU & 12.3 & 25.9 & & \\
    \bottomrule
  \end{tabular*}
\end{table}

\subsection{MPC Cost of the Private Detection Framework}
\label{sec:eval-mpc-cost}

We evaluate the MPC cost of the private detection framework on attention features
from ChatGLM3-6B.
The benchmark uses the 13-layer configuration selected by the preceding
utility--cost sweep and fixes $g=4$ grouped pooling, polynomial Tanh, the
offline-assisted comparison protocol, and offline BatchNorm folding.
Unless stated otherwise, all measurements use $n_P=100$ and report online cost
only; the offline dealer material is reported separately in
Appendix~\ref{sec:app-offline-cost}.

\begin{figure}[!t]
  \centering
  \includegraphics[width=\columnwidth]{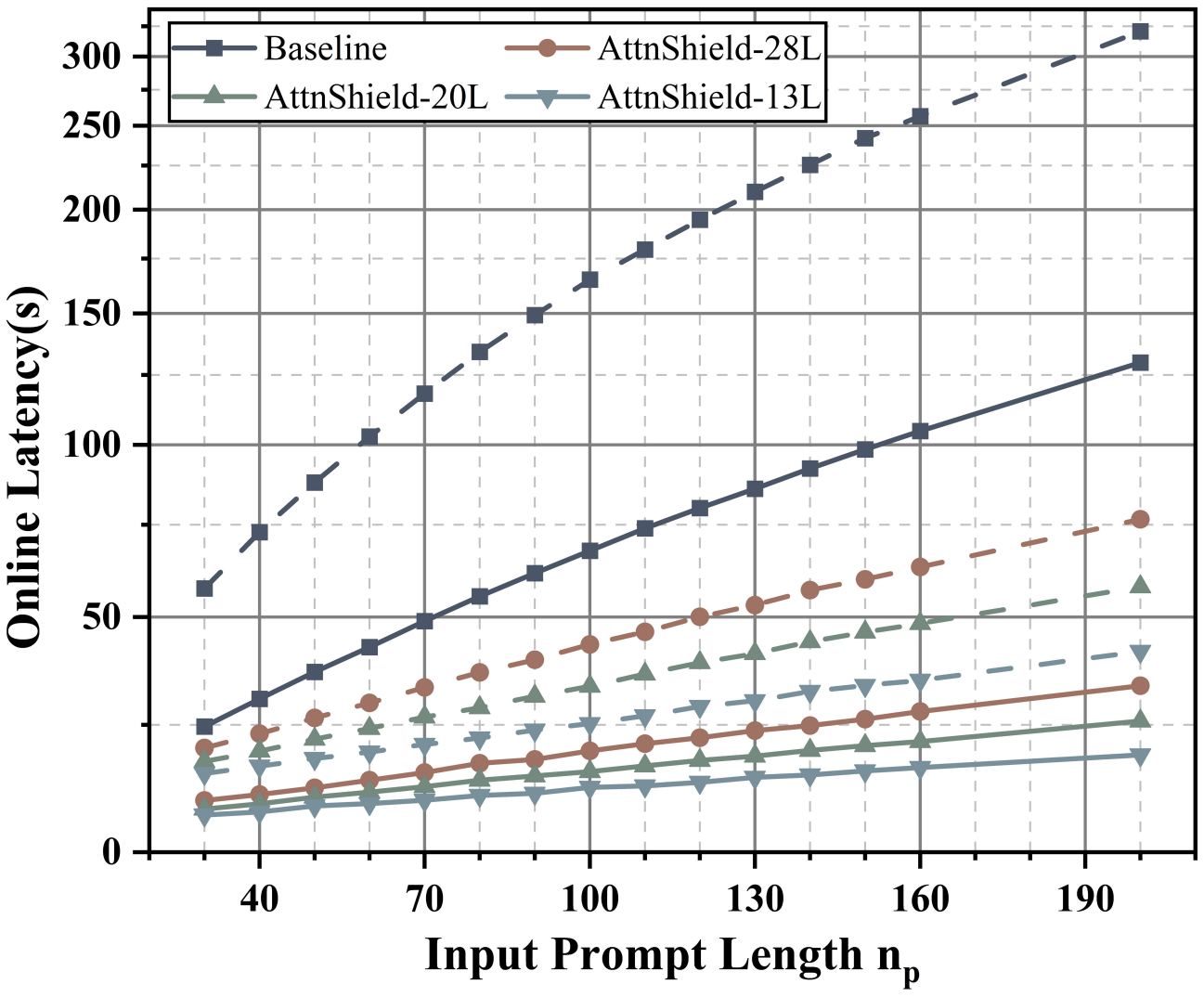}
  \caption{MPC online latency versus input prompt length.
  Solid/dashed: LAN/WAN; each label gives the number of retained layers;
  vertical axis: log scale.}
  \label{fig:prompt-scaling}
\end{figure}

\noindent\textbf{Ablation.}
The ablation isolates polynomial Tanh, the offline-assisted comparison protocol,
grouped Attentive Pooling, and offline layer selection; the resulting latency
ablation is reported in Table~\ref{tab:mpc-cost}.
Native tanh and binary comparison refer to CrypTen's default
implementations. Polynomial tanh and the offline-assisted comparison
protocol are described in Sections~\ref{sec:other-mpc-optimizations} and
\ref{sec:scoped-private-comparisons}; the latter is denoted
``Assisted'' in the ablation.
With the ungrouped baseline, the offline-assisted comparison setting corresponds to a
$2.2\times$--$2.5\times$ online speedup.
Grouped pooling lowers communication from 7.633~GB to 4.340~GB without changing
the round count, while the offline-assisted comparison protocol reduces it
further to 2.982~GB and the round count to 461.
Layer selection then reduces WAN latency from 41.326~s to 24.070~s at
the selected cost point.
At $n_P=200$, the representative 13-layer configuration reduces LAN online
latency from 129.82~s to 18.69~s and WAN online latency from 320.81~s to
41.57~s. The dependence on prompt length is shown in
Fig.~\ref{fig:prompt-scaling}.

\begin{table*}[t]
  \centering
  \small
  \renewcommand{\arraystretch}{1.05}
  \caption{Online MPC cost at $n_P=100$. Speedups are relative to the first
  row; bold: selected operating point; 28 denotes all layers of ChatGLM3-6B.}
  \label{tab:mpc-cost}
  \begin{tabular*}{\textwidth}{@{\extracolsep{\fill}}lllcrrrrrr@{}}
    \toprule
    \multirow{2}{*}{Tanh} & \multirow{2}{*}{Comparison} &
    \multirow{2}{*}{Pooling} & \multirow{2}{*}{Layers} &
    \multicolumn{2}{c}{LAN} & \multicolumn{2}{c}{WAN} &
    \multirow{2}{*}{\makecell{Comm.\\(GB)}} &
    \multirow{2}{*}{Rounds} \\
    \cmidrule(lr){5-6} \cmidrule(lr){7-8}
    & & & & Time (s) & $\times$ & Time (s) & $\times$ & & \\
    \midrule
  Native & Binary & Original & 28 & 67.502 & 1.0 & 164.324 & 1.0 &
    7.633 & 537 \\
  Polynomial & Binary & Original & 28 & 65.117 & 1.0 & 159.445 & 1.0 &
    8.150 & 535 \\
  Native & Assisted & Original & 28 & 31.111 & 2.2 & 72.034 & 2.3 &
    2.982 & 461 \\
  Polynomial & Assisted & Original & 28 & 29.253 & 2.3 & 66.229 & 2.5 &
    2.774 & 454 \\
  Native & Binary & Grouped & 28 & 40.850 & 1.7 & 98.320 & 1.7 &
    4.340 & 537 \\
    \midrule
  Polynomial & Assisted & Grouped & 28 & 18.604 & 3.6 & 41.326 & 4.0 &
    1.558 & 454 \\
  Polynomial & Assisted & Grouped & 20 & 14.751 & 4.6 & 32.300 & 5.1 &
    1.119 & 454 \\
  \textbf{Polynomial} & \textbf{Assisted} & \textbf{Grouped} & \textbf{13} &
    \textbf{11.167} & \textbf{6.0} & \textbf{24.070} & \textbf{6.8} &
    \textbf{0.736} & \textbf{454} \\
    \bottomrule
  \end{tabular*}
\end{table*}

Table~\ref{tab:mpc-cost} reports online MPC costs under LAN and WAN.
The three \Design{} configurations expose a monotonic layer-count trade-off:
\Design{}-20L provides an intermediate point between \Design{}-28L and
\Design{}-13L in both communication and online time, while all three
configurations use 454 protocol rounds. At the selected 13L operating point,
online communication falls from 7.633~GB to 0.736~GB under both networks, a
$10.4\times$ reduction, while protocol rounds fall from 537 to 454. The
reported latency reduction combines polynomial Tanh, the offline-assisted
comparison protocol, grouped pooling, and the selected layer set. The full
detector configuration also uses pre-inference BatchNorm folding and
range-aware scaling, whose fidelity effects are isolated in
Table~\ref{tab:mpc-fidelity}. Together, these optimizations achieve
$6.0\times$ LAN and $6.8\times$ WAN online speedup for private detection.

\subsection{MPC Fidelity}
\label{sec:eval-mpc-fidelity}

Using the 28-layer ChatGLM3-6B architecture as the
host LLM, we perform a cumulative ablation of a detector with grouped Attentive
Pooling to assess how MPC-friendly approximations affect decision fidelity.
Each row compares MPC inference with the plaintext baseline on the same input,
with offline BatchNorm folding, range-aware scaling, polynomial Tanh, and
an offline-assisted comparison protocol added in sequence.

As shown in Table~\ref{tab:mpc-fidelity}, the initial configuration, which
computes the BatchNorm inverse scale factor online, achieves 51.23\%
sample-level agreement and 0.00\% agreement on injected samples.
The online computation of the BatchNorm inverse scale distorts the token-level
scores, so the MPC detector produces too few consecutive injected-token
predictions to exceed the prompt-level threshold. Consequently, injected
prompts that are detected by the plaintext baseline are classified as clean
under MPC, resulting in 0.00\% injected agreement, while clean prompts receive
the same clean decision in both executions, resulting in 100.00\% clean
agreement.
Folding the inverse scale factor into the weights raises these values to
99.51\% and 100.00\%, respectively.
Range-aware scaling with $s=32$ increases token-level agreement from 92.23\%
to 97.60\%, whereas $s=48$ provides only a marginal additional gain while
introducing truncation error from plaintext reparameterization.
We therefore set $s=32$.
Combined with polynomial Tanh and the offline-assisted comparison protocol,
the final configuration achieves 97.55\% token-level agreement and 99.51\%
sample-level agreement.

\begin{table}[t]
  \centering
  \scriptsize
  \setlength{\tabcolsep}{2.0pt}
  \renewcommand{\arraystretch}{1.08}
  \caption{Decision fidelity of MPC detector inference against the plaintext
  baseline. Bold: full configuration.}
  \label{tab:mpc-fidelity}
  \begin{tabularx}{\columnwidth}{@{}
    >{\raggedright\arraybackslash}p{0.14\columnwidth}
    c
    >{\centering\arraybackslash}p{0.145\columnwidth}
    >{\centering\arraybackslash}p{0.135\columnwidth}
    *{4}{>{\centering\arraybackslash}X}
    @{}}
    \toprule
    \multicolumn{4}{c}{MPC optimization} &
    \multicolumn{4}{c}{Plaintext--MPC agreement (\%)} \\
    \cmidrule(lr){1-4} \cmidrule(l){5-8}
    \makecell{BN inverse\\scale} & Scale $s$ & Tanh approx. & Comp. &
    Token & Sample & Injected & Clean \\
    \midrule
    Online & 1 & Native & Binary & 77.70 & 51.23 & 0.00 & 100.00 \\
    Folded & 1 & Native & Binary & 92.23 & 99.51 & 100.00 & 99.04 \\
    Folded & 16 & Native & Binary & 96.51 & 99.01 & 97.98 & 100.00 \\
    Folded & 32 & Native & Binary & 97.60 & 99.51 & 98.99 & 100.00 \\
    Folded & 32 & Polynomial & Binary & 97.55 & 99.51 & 98.99 & 100.00 \\
    \rowcolor{lightgray}
    \textbf{Folded} & \textbf{32} & \textbf{Polynomial} &
    \textbf{Assisted} & \textbf{97.55} & \textbf{99.51} &
    \textbf{98.99} & \textbf{100.00} \\
    Folded & 48 & Native & Binary & 98.02 & 99.51 & 98.99 & 100.00 \\
    \bottomrule
  \end{tabularx}
\end{table}

\section{Discussion and Limitations}
\label{sec:discussion}

\noindent\textbf{Scope and Security Considerations.}
\Design{} is uniquely designed for secure private prompt-injection detection, outputting a Boolean judgment to indicate whether a request is flagged. Because this Boolean decision inherently reveals the detection status, deployments should combine \Design{} with standard application-level access controls and rate limiting to constrain this channel. The attacks considered here are basic single-input attacks; multi-query adaptive cases, multi-turn refinement, and tool-mediated injection are left to future work because they require a separate experimental protocol.

\noindent\textbf{Deployment Assumptions.}
\Design{} assumes that the host private LLM inference pipeline can provide the
attention features required by the detector directly as secret shares. The service
provider need not obtain their plaintext representation, and the host pipeline may
use any backend that yields compatible shares.
The design targets provider-operated private LLM inference rather than black-box APIs
that expose no internal activations. Because the provider operates both the
pipeline and the detector, the attention features need not cross an external
interface. They are produced inside the pipeline and routed to the detector as
shares at the layers selected offline. Under an MPC host these values already
exist as shares, and under a homomorphic-encryption host one conversion is
performed at the selected layers.
Host private LLM inference is beyond the scope
of this work. Its cost is determined by the host inference system, not by
detection, and is reported there; the cost reported here is the detection overhead
added to that pipeline. Private LLM inference itself is reported at seconds to
minutes per generated token~\cite{pang2023bolt,hao2022iron}, and detection runs
once per request, so this overhead remains limited relative to a complete
response.

\noindent\textbf{Security and Limitations.}
Our security analysis assumes a static semi-honest threat model with at most one
corrupted computation party, non-colluding computation parties, and a trusted
dealer for offline preprocessing. Active malicious
 deviations, side-channel leakage, and denial-of-service attacks are outside the
 current scope. The selected layer set
is determined for a host LLM architecture and workload distribution, so the
retained-layer count represents a workload-specific trade-off rather than a
task-invariant optimum. Future work includes extending \Design{} to active
security, broader LLM architectures, and changing workloads.

\section{Related Work}
\label{sec:related}

\noindent\textbf{Prompt-Injection Defenses.}
Prompt-injection attacks have been extensively investigated across direct instruction hijacking, indirect malicious content, multimodal inputs, and prompt-hacking competitions~\cite{perez2022ignore,greshake2023not,schulhoff2023hackaprompt,toyer2024tensortrust,bagdasaryan2023abusing,liu2024formalizing}.
Existing defensive countermeasures broadly fall into two categories:
\emph{prevention-based methods} that insulate model context through structured prompting or rewriting~\cite{chen2024struq}, and
\emph{detection-based methods} that identify suspicious behavior using auxiliary classifiers or internal attention features~\cite{hines2024defending,hsu2024attentiontracker,zhong2026attention}.
Rennervate~\cite{zhong2026attention} is the closest plaintext detector to our
setting: it extracts token-level injection signals directly from attention
features. Our work addresses the additional problem of evaluating this detector
when the attention features and detector state are secret-shared.
Existing defenses generally assume plaintext access to prompt strings,
intermediate activations, or detector inputs. In contrast, \Design{} uses MPC to
evaluate its detector within a private LLM inference deployment. The framework
receives internal attention features only as secret shares, evaluates them
privately, and releases only a Boolean prompt-injection detection result.

\noindent\textbf{Efficient Private Transformer Inference.}
Private neural-network inference has driven advances in homomorphic
encryption, secret sharing, mixed-protocol frameworks, and specialized hardware
acceleration~\cite{giladbachrach2016cryptonets,liu2017minionn,riazi2018chameleon,juvekar2018gazelle,mohassel2018aby3,wagh2019securenn,riazi2019xonn,mishra2020delphi,rathee2020cryptflow2,rathee2021sirnn,huang2022cheetah,watson2022piranha}.
For Transformer architectures, recent systems focus on reducing linear and nonlinear overheads via optimized homomorphic-encryption (HE) and MPC primitives~\cite{hao2022iron,pang2023bolt,dong2023puma,gupta2024sigma,luo2024secformer,chow2025shaft,lu2025bumblebee,wang2025siguard}, with emerging extensions toward private LLM fine-tuning~\cite{luo2026secptuning}.
Recent work has also proposed advanced lookup-table (LUT) techniques and
specialized comparison protocols for private Softmax, Tanh, and other nonlinear
functions~\cite{zheng2023securesoftmax,hou2024rotl,santos2024curl}.
These systems reduce the cost of private LLM inference but do not address the
detector interface and decision path required for prompt-injection detection over
confidential attention features.
\Design{} fills this gap and interoperates with, rather than replaces or
prescribes, the host inference pipeline.

\section{Conclusion}
\label{sec:conclusion}

We presented \Design{}, a private detection framework that performs
prompt-injection detection over secret-shared attention features. The framework
combines offline depth-stratified layer selection with MPC-friendly online
optimizations and decouples secure detector computation from the host private
LLM inference pipeline. Our results demonstrate that \Design{} can efficiently
realize attention-based prompt-injection detection over secret-shared features
while keeping user prompts, attention features, and intermediate detector states
confidential and preserving detection utility.

\section{Ethics Considerations}
\label{sec:ethics}

This work involves neither human subjects nor data collected from deployed
systems.
Detector training and evaluation use the public FIPI benchmark together with
synthetic injection variants generated from its base prompts, so no
institutional review board approval or consent procedure applies, and no
vulnerability of a production system is exploited or disclosed.
The framework reveals only a Boolean detection decision and provides no means of
constructing attacks, which limits its dual-use risk to the decision itself.
Host models and data are used under their respective licenses, and all
experiments run on locally hosted weights without exposing user prompts to third
parties.


\bibliographystyle{IEEEtran}
\bibliography{references}

@article{shamir1979share,
  author = {Shamir, Adi},
  title = {How to Share a Secret},
  journal = {Communications of the ACM},
  volume = {22},
  number = {11},
  pages = {612--613},
  doi = {10.1145/359168.359176},
  year = {1979}
}

@inproceedings{greshake2023not,
  author = {Greshake, Kai and Abdelnabi, Sahar and Mishra, Shailesh and Endres, Christoph and Holz, Thorsten and Fritz, Mario},
  title = {Not What You've Signed Up For: Compromising Real-World {LLM}-Integrated Applications with Indirect Prompt Injection},
  booktitle = {Proceedings of the 16th ACM Workshop on Artificial Intelligence and Security},
  pages = {79--90},
  year = {2023}
}

@misc{willison2022prompt,
  author = {Willison, Simon},
  title = {Prompt Injection Attacks against {GPT}-3},
  howpublished = {\url{https://simonwillison.net/2022/Sep/12/prompt-injection/}},
  year = {2022}
}

@inproceedings{liu2024formalizing,
  author = {Liu, Yupei and Jia, Yuqi and Geng, Runpeng and Jia, Jinyuan and Gong, Neil Zhenqiang},
  title = {Formalizing and Benchmarking Prompt Injection Attacks and Defenses},
  booktitle = {33rd USENIX Security Symposium},
  pages = {1831--1847},
  year = {2024}
}

@inproceedings{zhong2026attention,
  author = {Zhong, Yinan and Miao, Qianhao and Chen, Yanjiao and Deng, Jiangyi and Cheng, Yushi and Xu, Wenyuan},
  title = {Attention is All You Need to Defend Against Indirect Prompt Injection Attacks in {LLMs}},
  booktitle = {Network and Distributed System Security Symposium},
  year = {2026}
}

@misc{hines2024defending,
  author = {Hines, Keegan and Lopez, Gary and Hall, Matthew and Zarfati, Federico and Zunger, Yonatan and Kiciman, Emre},
  title = {Defending Against Indirect Prompt Injection Attacks with Spotlighting},
  howpublished = {arXiv preprint arXiv:2403.14720},
  year = {2024}
}

@misc{chen2024struq,
  author = {Chen, Sizhe and Piet, Julien and Sitawarin, Chawin and Wagner, David},
  title = {StruQ: Defending against Prompt Injection with Structured Queries},
  howpublished = {arXiv preprint arXiv:2402.06363},
  year = {2024}
}

@misc{hsu2024attentiontracker,
  author = {Hung, Kuo-Han and Ko, Ching-Yun and Rawat, Ambrish and Chung, I-Hsin and Hsu, Winston H. and Chen, Pin-Yu},
  title = {Attention Tracker: Detecting Prompt Injection Attacks in {LLMs}},
  howpublished = {arXiv preprint arXiv:2411.00348},
  year = {2024}
}

@misc{zhan2024injecagent,
  author = {Zhan, Qiusi and Liang, Zhixiang and Ying, Zifan and Kang, Daniel},
  title = {{InjecAgent}: Benchmarking Indirect Prompt Injections in Tool-Integrated Large Language Model Agents},
  howpublished = {arXiv preprint arXiv:2403.02691},
  year = {2024}
}

@misc{owasp2024llmtop10,
  author = {{OWASP}},
  title = {2025 Top 10 Risk \& Mitigations for {LLMs} and Gen {AI} Apps},
  howpublished = {\url{https://genai.owasp.org/llm-top-10}},
  year = {2025}
}

@misc{perez2022ignore,
  author = {P{\'e}rez, F{\'a}bio and Ribeiro, Ian},
  title = {Ignore Previous Prompt: Attack Techniques for Language Models},
  howpublished = {arXiv preprint arXiv:2211.09527},
  year = {2022}
}

@inproceedings{schulhoff2023hackaprompt,
  author = {Schulhoff, Sander and Pinto, Jeremy and Khan, Anaum and Bouchard, Louis-Fran{\c{c}}ois and Si, Chenglei and Anati, Svetlina and Tagliabue, Valen and Kost, Anson and Carnahan, Christopher and Boyd-Graber, Jordan},
  title = {Ignore This Title and {HackAPrompt}: Exposing Systemic Vulnerabilities of {LLMs} Through a Global Prompt Hacking Competition},
  booktitle = {Proceedings of the 2023 Conference on Empirical Methods in Natural Language Processing},
  pages = {4945--4977},
  year = {2023}
}

@inproceedings{toyer2024tensortrust,
  author = {Toyer, Sam and Watkins, Olivia and Mendes, Ethan Adrian and Svegliato, Justin and Bailey, Luke and Wang, Tiffany and Ong, Isaac and Elmaaroufi, Karim and Abbeel, Pieter and Darrell, Trevor and Ritter, Alan and Russell, Stuart},
  title = {Tensor Trust: Interpretable Prompt Injection Attacks from an Online Game},
  booktitle = {International Conference on Learning Representations},
  year = {2024}
}

@misc{bagdasaryan2023abusing,
  author = {Bagdasaryan, Eugene and Hsieh, Tsung-Yin and Nassi, Ben and Shmatikov, Vitaly},
  title = {{(Ab)using} Images and Sounds for Indirect Instruction Injection in Multi-Modal {LLMs}},
  howpublished = {arXiv preprint arXiv:2307.10490},
  year = {2023}
}

@inproceedings{mohassel2017secureml,
  author = {Mohassel, Payman and Zhang, Yupeng},
  title = {{SecureML}: A System for Scalable Privacy-Preserving Machine Learning},
  booktitle = {IEEE Symposium on Security and Privacy},
  pages = {19--38},
  year = {2017}
}

@inproceedings{knott2021crypten,
  author = {Knott, Brian and Venkataraman, Shobha and Hannun, Awni and Sengupta, Shubho and Ibrahim, Mark and van der Maaten, Laurens},
  title = {{CrypTen}: Secure Multi-Party Computation Meets Machine Learning},
  booktitle = {Advances in Neural Information Processing Systems},
  volume = {34},
  pages = {4961--4973},
  year = {2021}
}

@inproceedings{giladbachrach2016cryptonets,
  author = {Gilad-Bachrach, Ran and Dowlin, Nathan and Laine, Kim and Lauter, Kristin and Naehrig, Michael and Wernsing, John},
  title = {{CryptoNets}: Applying Neural Networks to Encrypted Data with High Throughput and Accuracy},
  booktitle = {International Conference on Machine Learning},
  year = {2016}
}

@inproceedings{liu2017minionn,
  author = {Liu, Jian and Juuti, Mika and Lu, Yao and Asokan, N.},
  title = {Oblivious Neural Network Predictions via {MiniONN} Transformations},
  booktitle = {ACM Conference on Computer and Communications Security},
  pages = {619--631},
  year = {2017}
}

@inproceedings{riazi2018chameleon,
  author = {Riazi, M. Sadegh and Weinert, Christian and Tkachenko, Oleksandr and Songhori, Ebrahim M. and Schneider, Thomas and Koushanfar, Farinaz},
  title = {Chameleon: A Hybrid Secure Computation Framework for Machine Learning Applications},
  booktitle = {ACM Asia Conference on Computer and Communications Security},
  pages = {707--721},
  year = {2018}
}

@inproceedings{juvekar2018gazelle,
  author = {Juvekar, Chiraag and Vaikuntanathan, Vinod and Chandrakasan, Anantha},
  title = {{GAZELLE}: A Low Latency Framework for Secure Neural Network Inference},
  booktitle = {USENIX Security Symposium},
  pages = {1651--1669},
  year = {2018}
}

@inproceedings{mohassel2018aby3,
  author = {Mohassel, Payman and Rindal, Peter},
  title = {{ABY3}: A Mixed Protocol Framework for Machine Learning},
  booktitle = {ACM Conference on Computer and Communications Security},
  pages = {35--52},
  year = {2018}
}

@article{wagh2019securenn,
  author = {Wagh, Sameer and Gupta, Divya and Chandran, Nishanth},
  title = {{SecureNN}: 3-Party Secure Computation for Neural Network Training},
  journal = {Proceedings on Privacy Enhancing Technologies},
  volume = {2019},
  number = {3},
  pages = {26--49},
  year = {2019}
}

@inproceedings{riazi2019xonn,
  author = {Riazi, M. Sadegh and Samragh, Mohammad and Chen, Hao and Laine, Kim and Lauter, Kristin and Koushanfar, Farinaz},
  title = {{XONN}: {XNOR}-Based Oblivious Deep Neural Network Inference},
  booktitle = {USENIX Security Symposium},
  pages = {1501--1518},
  year = {2019}
}

@inproceedings{mishra2020delphi,
  author = {Mishra, Pratyush and Lehmkuhl, Ryan and Srinivasan, Akshayaram and Zheng, Wenting and Popa, Raluca Ada},
  title = {{DELPHI}: A Cryptographic Inference Service for Neural Networks},
  booktitle = {USENIX Security Symposium},
  pages = {2505--2522},
  year = {2020}
}

@inproceedings{rathee2020cryptflow2,
  author = {Rathee, Deevashwer and Rathee, Mayank and Kumar, Nishant and Chandran, Nishanth and Gupta, Divya and Rastogi, Aseem and Sharma, Rahul},
  title = {{CrypTFlow2}: Practical 2-Party Secure Inference},
  booktitle = {ACM Conference on Computer and Communications Security},
  pages = {325--342},
  year = {2020}
}

@inproceedings{rathee2021sirnn,
  author = {Rathee, Deevashwer and Rathee, Mayank and Goli, Rahul Kranti Kiran and Gupta, Divya and Sharma, Rahul and Chandran, Nishanth and Rastogi, Aseem},
  title = {{SIRNN}: A Math Library for Secure {RNN} Inference},
  booktitle = {IEEE Symposium on Security and Privacy},
  year = {2021}
}

@inproceedings{huang2022cheetah,
  author = {Huang, Zhicong and Lu, Wen-jie and Hong, Cheng and Ding, Jiansheng},
  title = {Cheetah: Lean and Fast Secure {Two-Party} Deep Neural Network Inference},
  booktitle = {USENIX Security Symposium},
  pages = {809--826},
  year = {2022}
}

@inproceedings{watson2022piranha,
  author = {Watson, Jean-Luc and Wagh, Sameer and Popa, Raluca Ada},
  title = {Piranha: A {GPU} Platform for Secure Computation},
  booktitle = {USENIX Security Symposium},
  pages = {827--844},
  year = {2022}
}

@inproceedings{li2023mpcformer,
  author = {Li, Dacheng and Shao, Rulin and Wang, Hongyi and Guo, Han and Xing, Eric P. and Zhang, Hao},
  title = {{MPCFormer}: Fast, Performant and Private Transformer Inference with {MPC}},
  booktitle = {International Conference on Learning Representations},
  year = {2023}
}

@inproceedings{hao2022iron,
  author = {Hao, Meng and Li, Hongwei and Chen, Hanxiao and Xing, Pengzhi and Xu, Guowen and Zhang, Tianwei},
  title = {Iron: Private Inference on Transformers},
  booktitle = {Advances in Neural Information Processing Systems},
  volume = {35},
  pages = {15718--15731},
  year = {2022}
}

@inproceedings{pang2023bolt,
  author = {Pang, Qi and Zhu, Jinhao and M{\"o}llering, Helen and Zheng, Wenting and Schneider, Thomas},
  title = {{BOLT}: Privacy-Preserving, Accurate and Efficient Inference for Transformers},
  booktitle = {IEEE Symposium on Security and Privacy},
  year = {2024}
}

@inproceedings{chow2025shaft,
  author = {Kei, Andes Y. L. and Chow, Sherman S. M.},
  title = {{SHAFT}: Secure, Handy, Accurate, and Fast Transformer Inference},
  booktitle = {Network and Distributed System Security Symposium},
  year = {2025}
}

@inproceedings{zheng2023securesoftmax,
  author = {Zheng, Yu and Zhang, Qi and Chow, Sherman S. M. and Peng,  Yuxiang and Tan, Sijun and Li, Lichun and Yin, Shan},
  title = {Secure Softmax/Sigmoid for Machine-Learning Computation},
  booktitle = {Annual Computer Security Applications Conference},
  year = {2023}
}

@misc{dong2023puma,
  author = {Dong, Ye and Lu, Wen-jie and Zheng, Yancheng and Wu, Haoqi and Zhao, Derun and Tan, Jin and Huang, Zhicong and Hong, Cheng and Wei, Tao and Chen, Wenguang},
  title = {{PUMA}: Secure Inference of {LLaMA-7B} in Five Minutes},
  howpublished = {arXiv preprint arXiv:2307.12533},
  year = {2023}
}

@article{gupta2024sigma,
  author = {Gupta, Kanav and Jawalkar, Neha and Mukherjee, Ananta and Chandran, Nishanth and Gupta, Divya and Panwar, Ashish and Sharma, Rahul},
  title = {{SIGMA}: Secure {GPT} Inference with Function Secret Sharing},
  journal = {Proceedings on Privacy Enhancing Technologies},
  volume = {2024},
  number = {4},
  pages = {61--79},
  year = {2024}
}

@inproceedings{luo2024secformer,
  author = {Luo, Jinglong and Zhang, Yehong and Zhang, Zhuo and Zhang, Jiaqi and Mu, Xin and Wang, Hui and Yu, Yue and Xu, Zenglin},
  title = {{SecFormer}: Fast and Accurate Privacy-Preserving Inference for Transformer Models via {SMPC}},
  booktitle = {Findings of the Association for Computational Linguistics: ACL 2024},
  pages = {13333--13348},
  year = {2024}
}

@inproceedings{lu2025bumblebee,
  author = {Lu, Wen-jie and Huang, Zhicong and Gu, Zhen and Li, Jingyu and Liu, Jian and Hong, Cheng and Ren, Kui and Wei, Tao and Chen, Wenguang},
  title = {{BumbleBee}: Secure Two-party Inference Framework for Large Transformers},
  booktitle = {Network and Distributed System Security Symposium},
  year = {2025}
}

@inproceedings{wang2025siguard,
  author = {Wang, Xinqian and Liu, Xiaoning and Lai, Shangqi and Yi, Xun and Yuan, Xingliang},
  title = {{SIGuard}: Guarding Secure Inference with Post Data Privacy},
  booktitle = {Network and Distributed System Security Symposium},
  year = {2025}
}

@inproceedings{luo2026secptuning,
  author = {Luo, Jinglong and Zhang, Zhuo and Zhang, Yehong and Liu, Shiyu and Dong, Ye and Wang, Hui and Yu, Yue and Zhou, Xun and Xu, Zenglin},
  title = {{SecP-Tuning}: Efficient Privacy-Preserving Prompt Tuning for Large Language Models via {MPC}},
  booktitle = {International Conference on Learning Representations},
  year = {2026}
}

@misc{hou2024rotl,
  author = {Hou, Xiaoyang and Liu, Jian and Li, Jingyu and Zhang, Jiawen and Ren, Kui and Chen, Chun},
  title = {{ROTL}: Faster Lookup Table Evaluation},
  howpublished = {Manuscript},
  year = {2024}
}

@misc{santos2024curl,
  author = {Santos, Manuel B. and Mouris, Dimitris and Ugurbil, Mehmet and Jarecki, Stanislaw and Reis, Jos{\'e} and Sengupta, Shubho and de Vega, Miguel},
  title = {Curl: Private {LLMs} through Wavelet-Encoded Look-Up Tables},
  howpublished = {Manuscript},
  year = {2024}
}

@misc{zeng2024chatglm,
  author = {Zeng, Aohan and Xu, Bin and Wang, Bowen and Zhang, Chenhui and Yin, Da and others},
  title = {{ChatGLM}: A Family of Large Language Models from {GLM-130B} to {GLM-4} All Tools},
  howpublished = {arXiv preprint arXiv:2406.12793},
  year = {2024}
}

@misc{touvron2023llama2,
  author = {Touvron, Hugo and Martin, Louis and Stone, Kevin and Albert, Peter and Almahairi, Amjad and others},
  title = {{Llama} 2: Open Foundation and Fine-Tuned Chat Models},
  howpublished = {arXiv preprint arXiv:2307.09288},
  year = {2023}
}

@misc{penedo2023refinedweb,
  author = {Penedo, Guilherme and Malartic, Quentin and Hesslow, Daniel and Cojocaru, Ruxandra and Cappelli, Alessandro and others},
  title = {The {RefinedWeb} Dataset for {Falcon} {LLM}: Outperforming Curated Corpora with Web Data, and Web Data Only},
  howpublished = {arXiv preprint arXiv:2306.01116},
  year = {2023}
}

@inproceedings{canetti2001universally,
  author = {Canetti, Ran},
  title = {Universally Composable Security: A New Paradigm for Cryptographic Protocols},
  booktitle = {Proceedings 42nd IEEE Symposium on Foundations of Computer Science},
  pages = {136--145},
  year = {2001},
  organization = {IEEE}
}

@inproceedings{beaver1992efficient,
  author = {Beaver, Donald},
  title = {Efficient Multiparty Protocols Using Circuit Randomization},
  booktitle = {Advances in Cryptology---CRYPTO'91},
  pages = {420--432},
  year = {1992},
  publisher = {Springer}
}

@inproceedings{catrina2010improved,
  author = {Catrina, Octavian and de Hoogh, Sebastiaan},
  title = {Improved Primitives for Secure Multiparty Integer Computation},
  booktitle = {Security and Cryptography for Networks---SCN 2010},
  pages = {182--199},
  year = {2010},
  publisher = {Springer}
}

@inproceedings{damgard2006unconditionally,
  author = {Damg{\aa}rd, Ivan and Fitzi, Matthias and Kiltz, Eike and Nielsen, Jesper Buus and Toft, Tomas},
  title = {Unconditionally Secure Constant-Rounds Multi-party Computation for Equality, Comparison, Bits and Exponentiation},
  booktitle = {Theory of Cryptography---TCC 2006},
  pages = {285--304},
  year = {2006},
  publisher = {Springer}
}

\appendices

\section{Offline Dealer Material}
\label{sec:app-offline-cost}

The online cost reported in Section~\ref{sec:eval-mpc-cost} covers the
computation and communication of detector evaluation. It excludes the dealer
material consumed by the private-comparison protocol, which is generated offline
and is used only once per block invocation.
Table~\ref{tab:offline-cost} reports this material for the three retained-layer
counts of Table~\ref{tab:mpc-cost}, per evaluation at $n_P=100$.

\begin{table}[h!]
  \centering
  \footnotesize
  \renewcommand{\arraystretch}{1.05}
  \caption{Offline dealer material per evaluation versus online communication.}
  \label{tab:offline-cost}
  \begin{tabular*}{\columnwidth}{@{\extracolsep{\fill}}lrrrr@{}}
    \toprule
    Retained & \makecell{Dealer\\(s)} & \makecell{Storage\\(GB)} &
    \makecell{Online\\(GB)} & \makecell{Storage/\\online} \\
    \midrule
    28 & 6.07 & 1.230 & 1.558 & 0.79$\times$ \\
    20 & 3.86 & 0.883 & 1.119 & 0.79$\times$ \\
    \textbf{13} & \textbf{2.75} & \textbf{0.580} & \textbf{0.736} &
    \textbf{0.79$\times$} \\
    \bottomrule
  \end{tabular*}
\end{table}

Generating the material on the CPU platform of Table~\ref{tab:settings}
($2\times$ Xeon Platinum 8378C) takes 2.75~s at 13 layers and 6.07~s at
28 layers, and each party holds 0.580~GB and 1.230~GB respectively.
Both quantities grow approximately linearly with the retained-layer count,
because the detector issues a number of private comparisons proportional to the
feature volume, and every comparison consumes one mask-selector pair per block.
Across the three operating points, the stored material is consistently
$0.79\times$ the online communication of the corresponding evaluation, so the
offline cost does not overtake the online cost at any of them.
The comparison uses 4-bit blocks throughout, and no other block size is
evaluated.

\end{document}